\documentclass[12pt]{article}
\usepackage{newtxtext}
\pdfmapfile{+mtpro2.map}
\usepackage[lite]{mtpro2}
\usepackage[T1]{fontenc}
\usepackage[utf8]{inputenc}
\usepackage{amsmath,amsfonts,amssymb,amsthm,mathtools}
\usepackage{dsfont,bm}

\usepackage[semicolon,round,longnamesfirst]{natbib}
\usepackage[kerning=true,protrusion=true,expansion]{microtype}
\usepackage[a4paper,left=1.25in,right=1.25in,bottom=1.25in,top=1.25in]{geometry}
\usepackage{setspace}
\usepackage{comment}
\usepackage{dirtytalk}
\usepackage{titlesec}
\usepackage[title,titletoc,toc,page]{appendix}
\usepackage[dvipsnames]{xcolor}
\definecolor{mBlue}{HTML}{002FA7}
\definecolor{mGreen}{HTML}{009B55}
\definecolor{mOrange}{HTML}{FF4F00}
\definecolor{mBlack}{HTML}{004242}
\usepackage{pgfplots,tikz,tikz-3dplot}
\pgfplotsset{compat=newest}
\usepgfplotslibrary{fillbetween}
\pgfplotsset{soldot/.style={color=blue,only marks,mark=*}}
\usetikzlibrary{positioning,decorations.markings,arrows,arrows.meta}
\usepgfplotslibrary{patchplots,ternary}
\usepackage{graphics,caption,subcaption}
\usepackage[shortlabels]{enumitem}
\usepackage{accents}
\usepackage{url}
\usepackage{breakcites}
\usepackage{footmisc}
\usepackage[backref=page,breaklinks, pdftex]{hyperref}
\usepackage[nameinlink,noabbrev,capitalise]{cleveref}
\usepackage{theoremref}
\usepackage{algorithm}
\usepackage{algpseudocodex}
\makeatletter
\@clubpenalty=\clubpenalty
\makeatother
\titleformat{\section}[hang]{\normalfont\scshape\large}{\thesection.}{1em}{\centering}
\titleformat{\subsection}[hang]{\normalfont\itshape\bf}{\thesubsection.}{1em}{\centering}
\titleformat{\subsubsection}[hang]{\normalfont\itshape}{\thesubsubsection.}{1em}{\centering}
\let\originalparagraph\paragraph
\renewcommand{\paragraph}[2][.]{\originalparagraph{#2#1}}
\hypersetup{
 pdftitle={Ironing without Concavity},
 pdfauthor={Victor Augias},
 colorlinks=true,
 breaklinks=true,
 urlcolor=blue,
 linkcolor=mBlue,
 citecolor=NavyBlue
 }
\newtheoremstyle{mystyle}%
 {}%
 {}%
 {\itshape}%
 {}%
 {\bfseries}%
 {.}%
 { }%
 {\thmname{#1}\thmnumber{ #2}\thmnote{ (#3)}}%
\theoremstyle{plain}
\newtheorem{lemma}{Lemma}
\newtheorem{proposition}{Proposition}
\newtheorem{theorem}{Theorem}
\newtheorem*{theorem*}{Theorem}
\newtheorem{corollary}{Corollary}

\crefname{assumption}{assumption}{assumptions}
\Crefname{assumption}{Assumption}{Assumptions}

\makeatletter
\newcounter{parenttheorem}

\makeatother
\newtheoremstyle{mydefstyle}%
 {}%
 {}%
 {}%
 {}%
 {\bfseries}%
 {.}%
 { }%
 {\thmname{#1}\thmnumber{ #2}\thmnote{ (#3)}}%
\theoremstyle{mydefstyle}
\newtheorem{definition}{Definition}
\newtheorem{example}{Example}
\theoremstyle{remark}
\newtheorem{remark}{Remark}
\renewcommand*\appendixpagename{Appendix}
\makeatletter
\renewcommand{\@sec@pppage}{%
 \par
 \addvspace{4ex}%
 \@afterindentfalse
 {\parindent \z@ \centering
 \interlinepenalty \@M
 \normalfont
 \LARGE \bfseries \appendixpagename%
 \markboth{}{}\par}%
 \if@dotoc@pp
 \addappheadtotoc
 \fi
 \nobreak
 \vskip 3ex
 \@afterheading
}
\makeatother
\newcommand{\ubar}[1]{\underaccent{\bar}{#1}}

\makeatletter
\def\mathcolor#1#{\@mathcolor{#1}}
\def\@mathcolor#1#2#3{%
 \protect\leavevmode
 \begingroup
 \color#1{#2}#3%
 \endgroup
}
\makeatother

\DeclareMathOperator{\co}{\mathbf{co}}

\DeclareMathOperator{\argmax}{argmax}

\DeclareMathOperator{\Ind}{\mathbf{1}}

\newcommand{\diff}{\mathrm{d}}

\DeclareMathOperator{\ir}{\mathbf{ir}}
\makeatletter
\newcommand{\condlabel}[2]{\phantomsection\def\@currentlabel{#1}\label{#2}}
\makeatother
\title{\textbf{Ironing without Concavity\thanks{I thank Zi Yang Kang and Alex Tordjman for helpful comments. Support by the German Research Foundation (DFG) through CRC TR 224 EPoS (Project B01) is gratefully acknowledged. Claude (Anthropic) and GPT (OpenAI) were used for research assistance, and \texttt{Refine.ink} was used to check for consistency and clarity. All remaining errors are mine.}}}
\author{Victor Augias\thanks{University of Bonn, Department of Economics. Email: \href{mailto:vaugias@uni-bonn.de}{\texttt{vaugias@uni-bonn.de}}}}
\date{December 9, 2026}

\makeatletter
\newcommand{\constraint}[2]{\text{(#1)}\begingroup\def\@currentlabel{#1}\Hy@raisedlink{\hyper@anchorstart{constraint.#1}\hyper@anchorend}\def\@currentHref{constraint.#1}\ltx@label{{#2}}\endgroup}
\makeatother
\begin{document}

\maketitle

\begin{abstract}
 This paper extends \citeauthor{Toikka2011}'s \citeyearpar{Toikka2011} generalized ironing technique to objectives that need not be concave in the allocation level. Combining the inverse allocation approach of \citet{NoldekeSamuelson2007} with the interval dominance order of \citet{QuahStrulovici2009}, I derive a joint condition on the objective function and the type distribution under which ironing still characterizes optimal allocations. This condition is strictly weaker than concavity and strictly stronger than quasi-concavity. In the quasi-linear principal-agent model, it is implied by several established curvature conditions that do not require the virtual surplus to be concave. One such condition, due to \citet{Jullien2000}, is necessary and sufficient for the joint condition to hold for every type distribution and every choice of welfare weights on agent types.

 \medskip

 \noindent \emph{JEL classification codes}: C61, D40, D82, D86.

 \noindent \emph{Keywords}: Ironing; bunching; inverse allocation approach; interval dominance order; mechanism design; principal-agent model.
\end{abstract}

\section{Introduction}

Many problems in mechanism design and contract theory amount to choosing a nondecreasing function of the \emph{type} of an agent, the \emph{allocation}, to maximize the expectation of an objective that depends on the allocation level and on the agent's type. Formally, the problem is to maximize an integral functional of the form
\[
    \xi\mapsto\int_{\Theta} J\bigl(\xi(\theta),\theta\bigr) \, \diff F(\theta),
\]
over nondecreasing $\xi\colon \Theta \to X$ mapping types to allocation levels. When the monotonicity constraint on $\xi$ binds, solving the problem requires determining which types to \emph{bunch} at a common allocation level. Optimal control methods have traditionally been used to handle bunching, but their standard formulations characterize the solution implicitly and impose regularity restrictions that may exclude optimal allocations.\footnote{For instance, \citet{GuesnerieLaffont1984} and \citet{MaskinRiley1984} impose piecewise differentiability of the allocation.} For objectives $J(x,\theta)$ that are affine in the allocation level $x$, \citet{Myerson1981} provides a constructive procedure known as \emph{ironing}. Using convexification, the procedure constructs from the problem's primitives an \emph{ironed objective}, $\bar{J}(x,\theta)$, that can be maximized separately for each type to obtain an optimal allocation. \citet{Toikka2011} extends this construction to objectives in which the allocation and type may interact nonlinearly, assuming \emph{concavity} in the allocation level.\footnote{As noted by \citet{Carlier2001}, for strictly concave objectives, \citet[Chapter~IV]{Rochet1986} had already characterized the solution in his doctoral thesis. He shows that the optimal nondecreasing allocation is unique and continuous at every interior type, and that the first-order condition holds on average over types receiving the same allocation level.}

In the canonical quasi-linear principal-agent model, with agent utility $v(x,\theta)-\tau$ and principal payoff $\pi(x,\theta)+\tau$, the objective is the \emph{virtual surplus}, given by \[J(x,\theta) = \pi(x,\theta) + v(x,\theta) - \frac{1-F(\theta)}{f(\theta)} v_{\theta}(x,\theta).\]
Even when the total surplus $\pi(x,\theta)+v(x,\theta)$ is concave in $x$, as is often assumed, the virtual surplus may nevertheless fail to be globally concave due to the last term, which accounts for the cost to the principal of leaving \emph{information rents} to the agent. A natural question is whether ironing still works when the virtual surplus is not globally concave in the allocation level. 

This paper provides a sufficient joint condition on $J$ and $F$ under which \citeauthor{Toikka2011}'s ironing construction still characterizes optimal allocations. This condition is \emph{weaker} than concavity: if $J(\,\cdot\,,\theta)$ is concave for every $\theta$, the condition holds regardless of $F$. It is also \emph{stronger} than quasi-concavity: if the condition holds, $J(\,\cdot\,,\theta)$ is quasi-concave for $\diff F$-almost every type.  Under this sufficient condition, I also \emph{characterize all solutions}: an allocation $\xi$ is optimal if and only if (i) it maximizes the ironed objective $\bar{J}(\, \cdot\,,\theta)$ at almost every type; and (ii) it satisfies a \emph{pooling property}, which specifies when different types must receive the same allocation level.

The analysis relates the ironing construction of \citet{Toikka2011} to the \emph{inverse allocation approach} of \citet{NoldekeSamuelson2007} through the theory of \emph{monotone comparative statics}. I introduce the \emph{aggregate marginal objective}, given by
\[K(x,\theta) \coloneqq \int_{\theta}^{\bar{\theta}} J_{x}(x,t) \, \diff F(t),\]
and require that, for any two allocation levels $x$ and $x'$, with $x'$ greater than $x$, the function $K(x',\,\cdot\,)$ dominates $K(x,\,\cdot\,)$ by the \emph{interval dominance order} of \citet{QuahStrulovici2009}. I then follow the same steps as \citet{NoldekeSamuelson2007} by showing that the original problem is equivalent to an auxiliary problem in which one chooses the (nondecreasing) inverse $\xi^{-1}\colon X \to \Theta$ of the allocation $\xi$ so as to maximize
\[
    \int_{X} K\bigl(x,\xi^{-1}(x)\bigr) \, \diff x.
\]
The interval dominance order imposed on the family $\{K(x,\,\cdot\,)\}_{x\in X}$ ensures that the auxiliary problem can be solved by maximizing $K(x,\theta)$ with respect to $\theta$ for each $x$. This is because the interval dominance order is \emph{equivalent} to the set of maximizers of $K(x,\,\cdot\,)$ over every interval of types rising with $x$ in the \emph{strong set order} \citep[Theorem~1]{QuahStrulovici2009}. Finally, I show that every solution to the auxiliary problem can be mapped back to an allocation that maximizes the ironed objective $\bar{J}(\,\cdot\,,\theta)$ at almost every type. The reason is that ironing concavifies the aggregate marginal objective, which raises it without changing its maximum, and thus leaves it unchanged along every optimal inverse allocation.

I then study the implications of the main result for the quasi-linear principal-agent problem. I work with the following generalized version of the virtual surplus
\[
    J^{\Lambda}(x,\theta) = \pi(x,\theta) + v(x,\theta) - \frac{\Lambda(\theta)-F(\theta)}{f(\theta)} v_{\theta}(x,\theta),
\]
where $\Lambda$ is a cumulative distribution function over types. It reduces to the virtual surplus when $\Lambda$ puts all its mass on the lowest type. The function $\Lambda$ can represent the welfare weights that the principal attaches to the different types, the Lagrange multipliers on type-dependent participation constraints \citep{Jullien2000}, or the agent's belief about his type when he contracts before learning it \citep{Grubb2009}. I identify four standard curvature conditions that have been used to solve the principal-agent problem when the monotonicity constraint binds: the concavity of the generalized virtual surplus in the allocation level, which is the textbook case; two conditions of \citet{MaskinRiley1984}, one on the marginal virtual surplus aggregated over intervals of types and one on the price elasticity of demand; and a condition of \citet{Jullien2000} under which the problem becomes concave when the principal chooses the utility of each type instead of the allocation. I show that each of these conditions implies the joint condition, the condition on the price elasticity of demand only when $\Lambda(\theta)\geq F(\theta)$ for every type. Among them, the condition of \citet{MaskinRiley1984} on the marginal virtual surplus aggregated over intervals of types is the closest in spirit to the joint condition. It is stronger, because it orders the aggregate marginal objectives by the single crossing property of \citet{MilgromShannon1994}, which implies the interval dominance order. Like the joint condition, it depends on the type distribution and on $\Lambda$. By contrast, the condition of \citet{Jullien2000} bears on preferences alone: it is the only one of the four that implies the joint condition whatever $F$ and $\Lambda$, and a weak form of it is necessary for this.

\citet{Tokarski2026} also relaxes the concavity assumption of \citet{Toikka2011}, but takes a different route. When the objective is quasi-concave and a type-by-type maximizer of the objective is monotone on each of finitely many intervals of types, he shows that a solution, if one exists, can be found by truncating this maximizer. Neither result implies the other. His condition on the objective is weaker than the joint condition, but he restricts the shape of the type-by-type maximizer, whereas the joint condition imposes no such restriction and yields a characterization of all the solutions by ironing.

The paper is organized as follows. \Cref{sec:preliminaries} sets up the problem and the ironed objective. \Cref{sec:main_result} states the condition and the main result, and \cref{sec:implications} relates it to concavity and to quasi-concavity, and derives properties of the solutions. \Cref{sec:screening} applies these results to the principal-agent model. Readers mainly interested in this application can read it right after \cref{sec:main_result}. \Cref{sec:proof} proves the main result, and \cref{sec:conclusion} concludes.

\section{Preliminaries}\label{sec:preliminaries}

\subsection{The Problem}\label{sec:problem}

Let $X \coloneqq [0,\bar{x}]$ and $\Theta \coloneqq [\ubar{\theta},\bar{\theta}]$, where $\bar{x}>0$ and $\ubar{\theta}<\bar{\theta}$. Let $\mathcal{F}$ denote the set of continuous and strictly increasing cumulative distribution functions on $\Theta$ that equal zero at $\ubar{\theta}$, and let $F\in\mathcal{F}$. Define
\[
 \mathcal{X} \coloneqq \bigl\{ \xi\colon \Theta\to X \bigm\vert \text{$\xi$ is nondecreasing} \bigr\}.
\]
The elements of $X$ are called \emph{allocation levels}, those of $\Theta$ \emph{types}, and those of $\mathcal{X}$ \emph{allocations}. Consider the functional optimization problem
\begin{equation*}\label{eqn:problem}
 \max_{\xi\in\mathcal{X}} \int_{\Theta} J\bigl(\xi(\theta),\theta\bigr) \, \diff F(\theta), \tag{P}
\end{equation*}
where the \emph{objective} $J\colon X\times\Theta\to\mathbb{R}$ satisfies the following regularity conditions:
\begin{enumerate}[(i)]
 \item For every $\theta\in\Theta$, $x\mapsto J(x,\theta)$ is continuously differentiable on $X$. Its derivative $x\mapsto J_{x}(x,\theta)$ is called the \emph{marginal objective}.
 \item For every $x\in X$, $\theta\mapsto J(x,\theta)$ is Borel measurable on $\Theta$.
 \item The functions $\theta\mapsto J(0,\theta)$ and $(x,\theta) \mapsto J_x(x,\theta)$ are bounded.
\end{enumerate}
Under these conditions, for every $x\in X$, $\theta\mapsto J_x(x,\theta)$ is Borel measurable, because it is a pointwise limit of difference quotients of $J$. Hence, $J$ and $J_{x}$ are \emph{Carathéodory functions}, that is, continuous in $x$ and measurable in $\theta$, so that they are jointly measurable \citep[Lemma~4.51]{AliprantisBorder2006}. Moreover, $J$ is bounded by (i) and (iii). Therefore, the integral in \eqref{eqn:problem}, called the \emph{value} of the allocation $\xi$, is well defined, and the maximum is attained by Helly's selection theorem \citep[see, for instance,][Exercise~7.13]{Rudin1976} and the bounded convergence theorem.

\subsection{The Ironing Operator}\label{sec:ironing_operator}

I start by defining the \emph{ironing operator}, following the construction of \citet{Myerson1981}. Let $W\in\mathcal{F}$, and let $W^{-1}\colon [0,1]\to\Theta$ denote its quantile function. Given a bounded Borel measurable function $\varphi\colon \Theta\to\mathbb{R}$, for every $p\in[0,1]$, define
\[
 \Phi(p) \coloneqq \int_0^p \varphi\bigl(W^{-1}(q)\bigr) \, \diff q.
\]
Let $\co[\Phi]$ denote the greatest convex minorant of $\Phi$ on $[0,1]$, and let $\partial_+\co[\Phi](p)$ denote its right-hand derivative at $p\in [0,1)$.

\begin{definition}[Ironing Operator]
The \emph{$W$-ironing operator} maps $\varphi$ to the function $\ir_W[\varphi]$ from $\Theta$ to $\mathbb{R}$ defined, for every $\theta\in[\ubar{\theta},\bar{\theta})$, by
\[
 \ir_W[\varphi](\theta) \coloneqq \partial_+\co[\Phi]\bigl(W(\theta)\bigr),
\]
and extended to the upper endpoint of $\Theta$ by its left limit:
\[
 \ir_W[\varphi](\bar{\theta}) \coloneqq \lim_{\theta\to\bar{\theta}^{-}} \ir_W[\varphi](\theta).
\]
\end{definition}

By construction, $\ir_W[\varphi]$ is nondecreasing and right-continuous on $\Theta$, and is bounded by $\sup_{\theta\in\Theta}\lvert\varphi(\theta)\rvert$.

\begin{remark}[Ironing as an Orthogonal Projection]
The ironing operator has a natural geometric interpretation. The function $\ir_W[\varphi]$ is the \emph{orthogonal projection} of $\varphi$ onto the closed convex cone of nondecreasing functions in $L^{2}(\Theta; \diff W)$, that is, the nondecreasing function closest to $\varphi$ in the $\diff W$-weighted quadratic distance \citetext{after the change of variable $p=W(\theta)$, see \citealp[Chapter~IV, p.~64]{Rochet1986}, and the proof of Lemma~7 in \citealp{Kang2023}}. In statistics, this projection is known as the \emph{isotonic regression} of $\varphi$ \citep{BarlowEtAl1972,RobertsonEtAl1988}.\footnote{For the characterization of the isotonic regression of a function on an interval as the slope of a greatest convex minorant, see \citet[p.~726]{Mammen1991} and, for a proof, \citet[Lemma~2]{AnevskiSoulier2011}.}
\end{remark}

\subsection{The Ironed Objective}

Following \citet{Toikka2011}, I construct the ironed objective by applying the $F$-ironing operator to the marginal objective at each allocation level. For every $(x,\theta)\in X\times\Theta$, the \emph{ironed objective} is\footnote{By \cref{lem:ironed_objective} below, the function $(x,\theta)\mapsto\ir_F\bigl[J_x(x,\,\cdot\,)\bigr](\theta)$ is jointly measurable on $X\times\Theta$, so that $\bar{J}$ is well defined.}
\[
 \bar{J}(x,\theta) \coloneqq J(0,\theta)+\int_0^x \ir_F\bigl[J_x(y,\,\cdot\,)\bigr](\theta) \, \diff y.
\]
For every $\theta\in\Theta$, define the set of maximizers and the maximum value of $\bar{J}(\,\cdot\,,\theta)$ by
\[
 X^\star(\theta) \coloneqq \underset{x\in X}{\argmax}\;\bar{J}(x,\theta),
 \qquad \text{and} \qquad
 \bar{J}^{\star}(\theta) \coloneqq \max_{x\in X}\bar{J}(x,\theta).
\]
Since $\ir_F\bigl[J_x(x,\,\cdot\,)\bigr]$ is bounded by $\sup_{(y,t)\in X\times\Theta}\lvert J_x(y,t)\rvert$ for every $x\in X$, the function $x\mapsto \bar{J}(x,\theta)$ is Lipschitz continuous on $X$ for every $\theta\in\Theta$.\footnote{Moreover, since $\ir_F\bigl[J_x(x,\,\cdot\,)\bigr]$ is nondecreasing for every $x\in X$, so is $\theta\mapsto\bar{J}(x,\theta)-J(0,\theta)$. Hence, $\theta\mapsto\bar{J}^{\star}(\theta)-J(0,\theta)$ is bounded and nondecreasing, and $\bar{J}^{\star}$ is integrable with respect to $F$.} Hence, for every $\theta\in\Theta$, $X^\star(\theta)$ is nonempty and compact, and its smallest and largest elements are denoted by
\[
 \xi_\star(\theta) \coloneqq \min X^\star(\theta),
 \qquad
 \xi^\star(\theta) \coloneqq \max X^\star(\theta).
\]
I refer to $\xi_\star$ and $\xi^\star$ as the \emph{extremal selections}.

\section{The Main Result}\label{sec:main_result}

\subsection{Condition \texorpdfstring{(\hyperref[cond:C]{AMO-IDO})}{(AMO-IDO)}}

For every $(x,\theta) \in X\times \Theta$, define
\begin{equation*}\label{eqn:AMO}
 K(x,\theta) \coloneqq \int_{\theta}^{\bar{\theta}} J_{x}(x,t) \, \diff F(t). \tag{AMO}
\end{equation*}
I call the function $K$ the \emph{aggregate marginal objective}, because $K(x,\theta)$ aggregates the marginal objective at $x$ over the types above $\theta$. The main condition of this paper, condition \eqref{cond:C} below, orders the functions $K(x,\,\cdot\,)$, as $x$ increases, according to the following notion from the theory of monotone comparative statics.

\begin{definition}[Interval Dominance Order, \citealp{QuahStrulovici2009}]
 Let $g\colon X\times \Theta \to \mathbb{R}$, and let $x,x'\in X$. We say that $g(x',\,\cdot\,)$ \emph{dominates} $g(x,\,\cdot\,)$ \emph{by the interval dominance order} (IDO for short) if, for every $\theta,\theta'\in \Theta$ such that $\theta < \theta'$ and $g(x,\theta') \geq g(x,t)$ for every $t\in[\theta,\theta']$, we have
 \begin{equation*}
 g(x',\theta') \geq g(x',\theta),
 \qquad \text{and} \qquad
 g(x,\theta') > g(x,\theta) \implies g(x',\theta') > g(x',\theta).
 \end{equation*}
 We say that $\bigl\{g(x,\,\cdot\,)\bigr\}_{x\in X}$ is an \emph{IDO family} if $g(x',\,\cdot\,)$ dominates $g(x,\,\cdot\,)$ by the IDO for every $x,x'\in X$ such that $x<x'$.
\end{definition}

\condlabel{AMO-IDO}{cond:C}I say that condition \eqref{cond:C} holds if $\bigl\{K(x,\,\cdot\,)\bigr\}_{x\in X}$ is an IDO family.\footnote{\citet{QuahStrulovici2009} also require every function in an IDO family to attain its maximum on every closed interval of its domain. This requirement holds here because $\theta\mapsto K(x,\theta)$ is continuous for every $x\in X$.} Under this condition, if a type $\theta'$ maximizes $K(x,\,\cdot\,)$ over an interval $[\theta,\theta']$, then it also maximizes $K(x',\,\cdot\,)$ over this interval for every $x'>x$.

Condition \eqref{cond:C} can be stated directly in terms of the marginal objective. For every $x\in X$ and $\theta,\theta'\in\Theta$ such that $\theta<\theta'$,
\begin{equation*}
 K(x,\theta)-K(x,\theta') = \int_{\theta}^{\theta'} J_{x}(x,s) \, \diff F(s),
\end{equation*}
which is the average of the marginal objective at $x$ over the types between $\theta$ and $\theta'$, multiplied by their mass. Condition \eqref{cond:C} therefore requires that, for every $x,x'\in X$ and $\theta,\theta'\in \Theta$ such that $x<x'$ and $\theta < \theta'$,
\begin{equation*}
 \biggl[\forall\,t\in[\theta,\theta'],\ \int_{t}^{\theta'} J_{x}(x,s) \, \diff F(s) \leq 0\biggr] \implies \int_{\theta}^{\theta'} J_{x}(x',s) \, \diff F(s) \leq 0,
\end{equation*}
with strict inequality whenever $\int_{\theta}^{\theta'} J_{x}(x,s) \, \diff F(s) < 0$.

Such averages are the relevant objects when the monotonicity constraint binds. When a solution \emph{bunches} a nondegenerate interval of types at a common allocation level, the first-order condition need hold only on average over the bunch.

Condition \eqref{cond:C} implies that the maximizers of $K(x,\,\cdot\,)$ over $\Theta$ rise with $x$, in a suitable sense. The proof of \cref{thm:ironing_IDO} (\cref{sec:proof}) uses the condition only through this property (see \cref{rem:not_necessary} below). For every $x\in X$, let
\begin{equation*}
 \Theta^{\star}(x) \coloneqq \underset{\theta\in \Theta}{\argmax} \; K(x,\theta),
\end{equation*}
which is nonempty because $\theta\mapsto K(x,\theta)$ is continuous.

\begin{lemma}[\citealp{QuahStrulovici2009}, Theorem~1]\label{lem:sso}
 Suppose that condition \eqref{cond:C} holds. Then, for every $x,x'\in X$ such that $x<x'$, $\Theta^{\star}(x')$ dominates $\Theta^{\star}(x)$ in the \emph{strong set order}, that is, for every $\theta\in\Theta^{\star}(x)$ and $\theta'\in\Theta^{\star}(x')$, we have $\min\{\theta,\theta'\}\in\Theta^{\star}(x)$ and $\max\{\theta,\theta'\}\in\Theta^{\star}(x')$.
\end{lemma}

\subsection{The Pooling Property}\label{sec:pooling}

For every $(x,\theta)\in X\times\Theta$, define
\begin{equation*}
 \bar{K}(x,\theta) \coloneqq \int_{\theta}^{\bar{\theta}} \ir_F\bigl[J_x(x,\,\cdot\,)\bigr](t) \, \diff F(t).
\end{equation*}
The function $\bar{K}$ is the counterpart of the aggregate marginal objective $K$ for the ironed objective. I call the set
\begin{equation*}
 \mathcal{I} \coloneqq \bigl\{(x,\theta)\in X\times\Theta \bigm\vert K(x,\theta)<\bar{K}(x,\theta)\bigr\}
\end{equation*}
the \emph{ironing region}.\footnote{For $\Phi$ defined as in \cref{sec:ironing_operator} with $\varphi=J_x(x,\,\cdot\,)$ and $W=F$, equations \eqref{eqn:K_quantile} and \eqref{eqn:Kbar_quantile} in \cref{sec:proof_part_i} imply that $(x,\theta)\in\mathcal{I}$ if and only if $\co[\Phi]\bigl(F(\theta)\bigr)<\Phi\bigl(F(\theta)\bigr)$.} At every point $(x,\theta)$ of this region, ironing replaces the marginal objective at $x$ by its average over an interval of types that contains $\theta$ in its interior. The main result involves the following property of allocations.

\begin{definition}[Pooling Property]\label{def:pooling}
 An allocation $\xi\in\mathcal{X}$ has the \emph{pooling property} if it is constant on every interval $U\subseteq\Theta$ such that $\bigl(\xi(\theta),\theta\bigr)\in\mathcal{I}$ for every $\theta\in U$.
\end{definition}

In words, an allocation has the pooling property if it does not vary over any interval of types on which its graph stays in the ironing region, that is, it bunches those types at a common allocation level.\footnote{When $J$ is separable in the sense of \citet[Definition~3.1]{Toikka2011}, with $a'(x)>0$ in his notation, \cref{def:pooling} is equivalent to his pooling property (Definition~3.5).}

\subsection{The Theorem}

\citet{Toikka2011} shows that, when $x\mapsto J(x,\theta)$ is concave for every $\theta\in\Theta$, problem \eqref{eqn:problem} can be solved by maximizing the ironed objective $\bar{J}$ at every type. I show that this result remains valid under condition \eqref{cond:C}.

\begin{theorem}\label{thm:ironing_IDO}
 Suppose that condition \eqref{cond:C} holds.
 \begin{enumerate}[(i)]
 \item The value of problem \eqref{eqn:problem} is obtained by maximizing the ironed objective at every type:
 \[
 \max_{\xi\in\mathcal{X}} \int_\Theta J\bigl(\xi(\theta),\theta\bigr) \, \diff F(\theta)
 =\int_\Theta \bar{J}^{\star}(\theta) \, \diff F(\theta).
 \]
 \item An allocation $\xi\in\mathcal{X}$ solves \eqref{eqn:problem} if and only if $\xi(\theta)\in X^\star(\theta)$ for $\diff F$-almost every $\theta\in\Theta$ and $\xi$ has the pooling property. Moreover, $\xi_\star$ and $\xi^\star$ are nondecreasing, have the pooling property, and thus solve \eqref{eqn:problem}.
 \end{enumerate}
\end{theorem}

For concave objectives, Theorems~4.4 and~4.5 in \citet{Toikka2011} establish part~(i), the optimality of $\xi_\star$ and $\xi^\star$, and the fact that every solution maximizes the ironed objective at $\diff F$-almost every type. He also states without proof a characterization of the solutions in terms of what he calls a generalized pooling property \citep[footnote~12]{Toikka2011}.\footnote{\citeauthor{Toikka2011}'s generalized pooling property is stronger than the pooling property of \cref{def:pooling}, because it also rules out jumps of the allocation across the ironing region. Under condition \eqref{cond:C}, optimality rules out such jumps, so that every solution has both properties (see \cref{sec:proof_part_ii}).}

\paragraph{Idea of the proof} The proof, in \cref{sec:proof}, combines three ideas. The first, borrowed from \citet{GoldmanLelandSibley1984}, \citet[Section~8.2]{Wilson1993}, and \citet{NoldekeSamuelson2007}, is to work with the inverse of an allocation. For every allocation $\xi\in\mathcal{X}$, its inverse $\xi^{-1}$ associates to every allocation level $x$ the smallest type that receives at least $x$. Up to a constant, the value of an allocation is then the integral over $x$ of $K$ evaluated along its inverse (see \cref{lem:inv_ass} below). Because $\xi$ is nondecreasing, its inverse is also nondecreasing.

As \citet[Lemma~6]{NoldekeSamuelson2007} and \citet[Online Appendix~B.1]{CorraoFlynnSastry2023} show, when $x\mapsto J(x,\theta)$ is concave for every $\theta\in\Theta$, $K$ has increasing differences on $X\times\Theta$. Therefore, the integral can be maximized pointwise, by choosing, at every allocation level $x$, a type that maximizes $K(x,\,\cdot\,)$. Increasing differences is stronger than needed. Under condition \eqref{cond:C}, \cref{lem:sso} shows that the maximizers of $K(x,\,\cdot\,)$ still rise with $x$, so that the integral can still be maximized pointwise (see \cref{lem:sol_aux} below).

The third idea, which is new, connects the first two with the ironed objective of \citet{Toikka2011}. Replacing the objective $J$ by the ironed objective $\bar{J}$ replaces the aggregate marginal objective $K$ by its concavified version in quantile space, $\bar{K}$ (see \cref{sec:proof_part_i}). Since a concavification lies above the original function and has the same maximum, ironing does not lower the value of any allocation, and does not raise it above the value obtained by maximizing $K(x,\,\cdot\,)$ at every $x$. By the second idea, maximizing $K(x,\,\cdot\,)$ at every $x$ yields the value of the problem. Translated back to $J$, this means that maximizing $\bar{J}$ at every type attains the maximal value of the problem. Since $\bar{J}$ has increasing differences, as in \citet{Toikka2011}, maximizing it at every type yields a valid allocation (see \cref{lem:ironed_objective} below), which proves part~(i). An allocation then solves \eqref{eqn:problem} if and only if it maximizes $\bar{J}$ at $\diff F$-almost every type and its value is the same under $J$ as under $\bar{J}$. As in \citet{Myerson1981} and \citet{Toikka2011}, the latter requires the allocation to be constant where ironing averages the marginal objective. Equal values also rule out jumps of the allocation across the ironing region, which the pooling property alone does not. For allocations that maximize $\bar{J}$ at $\diff F$-almost every type, condition \eqref{cond:C} ensures that the pooling property already rules out such jumps, so that equal values amount exactly to the pooling property (see \cref{sec:proof_part_ii}).

\section{Sufficient Conditions and Implications}\label{sec:implications}

\subsection{Sufficient Conditions}\label{sec:weaker_than_concavity}

The two conditions of this subsection bear on the objective alone, and each of them implies condition \eqref{cond:C} for every $F\in\mathcal{F}$.

\paragraph{Concavity in the allocation level} The following corollary recovers Theorems~4.4 and~4.5 in \citet{Toikka2011} under weaker regularity conditions. His conditions require $F$ to admit a positive density and $J$ to be continuously differentiable on an open set containing $X\times\Theta$.
\begin{corollary}\label{cor:ironing_concavity}
 Suppose that, for every $\theta\in\Theta$, $x\mapsto J(x,\theta)$ is concave. Then condition \eqref{cond:C} holds for every $F\in\mathcal{F}$, and hence so do the conclusions of \cref{thm:ironing_IDO}.
\end{corollary}
\begin{proof}[Proof of \cref{cor:ironing_concavity}]
 Since $x\mapsto J(x,\theta)$ is concave for every $\theta\in\Theta$, $x\mapsto J_{x}(x,\theta)$ is nonincreasing. Hence, for every $\theta,\theta'\in\Theta$ such that $\theta<\theta'$, the difference $K(x,\theta')-K(x,\theta)=-\int_{\theta}^{\theta'}J_{x}(x,t)\,\diff F(t)$ is nondecreasing in $x$. That is, $K$ has increasing differences, which implies that $\bigl\{K(x,\,\cdot\,)\bigr\}_{x\in X}$ is an IDO family \citep{QuahStrulovici2009}.
\end{proof}

The converse of \cref{cor:ironing_concavity} does not hold, as the following example shows.
\begin{example}\label{ex:not_concave}
 Let $X=\Theta=[0,1]$, and consider the objective
 \begin{equation*}
 J(x,\theta) \coloneqq (4\theta-1)(3\theta-2)\bigl(x+\theta x^{2}\bigr),
 \end{equation*}
 so that $J_{x}(x,\theta) = (4\theta-1)(3\theta-2)(1+2\theta x)$. Condition \eqref{cond:C} holds for every $F\in\mathcal{F}$ by \cref{prop:sufficient} below, applied with $a(x,\theta)=1+2\theta x$. Indeed, $J_{x}(x,\theta)/a(x,\theta)$ does not depend on $x$, and, for every $x,x'\in X$ and $\theta,\theta'\in\Theta$,
 \begin{equation*}
 \frac{a(x',\theta')}{a(x,\theta')}-\frac{a(x',\theta)}{a(x,\theta)} = \frac{2(x'-x)(\theta'-\theta)}{(1+2\theta' x)(1+2\theta x)}.
 \end{equation*}
 However, for every $\theta\in(0,1/4)\cup(2/3,1]$, $J_{xx}(x,\theta)=2\theta(4\theta-1)(3\theta-2)$ is positive, so that $x\mapsto J(x,\theta)$ is not concave.
\end{example}

\paragraph{A condition on the marginal objective}\label{sec:sufficient_condition} The following proposition gives a sufficient condition that bears on the marginal objective alone.
\begin{proposition}\label{prop:sufficient}
 Suppose that there exists a function $a\colon X\times\Theta\to(0,\infty)$ such that, for every $\theta\in\Theta$, the function $x\mapsto J_{x}(x,\theta)/a(x,\theta)$ is nonincreasing, and such that $a$ is \emph{log-supermodular}, that is, for every $x,x'\in X$ such that $x<x'$, the function $\theta\mapsto a(x',\theta)/a(x,\theta)$ is nondecreasing.
 Then condition \eqref{cond:C} holds for every $F\in\mathcal{F}$.
\end{proposition}
The proof of \cref{prop:sufficient} is in Appendix~\ref{app:proof_sufficient}. By Proposition~2 in \citet{QuahStrulovici2009}, condition \eqref{cond:C} holds if, for every $x,x'\in X$ such that $x<x'$, the marginal objective at $x'$ is at most the marginal objective at $x$ times a positive and nondecreasing function of the type. Here, this function is $\theta\mapsto a(x',\theta)/a(x,\theta)$. The assumption of \cref{prop:sufficient} does not involve the distribution, and it is thus easy to check in applications.

When $a$ is continuous in its first argument, this assumption states that, for every $\theta\in\Theta$, $J(x,\theta)$ is a concave function of $\int_{0}^{x}a(y,\theta)\,\diff y$. This change of variable may depend on the type, provided that it becomes more convex as the type increases.\footnote{The function $a$ is log-supermodular if and only if, for every $\theta,\theta'\in\Theta$ such that $\theta<\theta'$, the function $x\mapsto a(x,\theta')/a(x,\theta)$ is nondecreasing, that is, $\int_{0}^{x}a(y,\theta')\,\diff y$ is a convex function of $\int_{0}^{x}a(y,\theta)\,\diff y$. When $a$ is differentiable in $x$, this means that $\theta\mapsto a_{x}(x,\theta)/a(x,\theta)$ is nondecreasing for every $x\in X$.} When $a$ is constant, $x\mapsto J(x,\theta)$ is concave. When $a$ does not depend on $\theta$, the change of variable merely relabels the allocation levels in problem \eqref{eqn:problem}, whose objective is concave in the new variable. In \cref{ex:not_concave}, the change of variable depends on the type.

\subsection{Implications}

\subsubsection{A Necessary Condition}\label{sec:necessary}

\paragraph{Quasi-concavity} Condition \eqref{cond:C} applies to arbitrarily short intervals of types, so that it also restricts the shape of $J$ at individual types. I call a type $\theta\in\Theta$ a \emph{continuity type} if $J_{x}(x,\,\cdot\,)$ is continuous at $\theta$ for every $x\in X$.
\begin{proposition}\label{prop:quasi_concavity}
 Suppose that condition \eqref{cond:C} holds for some $F\in\mathcal{F}$. Then $x\mapsto J(x,\theta)$ is quasi-concave for $\diff F$-almost every $\theta\in\Theta$, and for every continuity type $\theta\in\Theta$.
\end{proposition}
Hence, if $x\mapsto J(x,\theta)$ is not quasi-concave at some continuity type $\theta$, then condition \eqref{cond:C} fails for every $F\in\mathcal{F}$. Quasi-concavity cannot be guaranteed at every type without further assumptions, because problem \eqref{eqn:problem} and condition \eqref{cond:C} are unaffected when $J$ is modified on a set of types of $\diff F$-measure zero. The proof of \cref{prop:quasi_concavity} is in Appendix~\ref{app:proof_quasi_concavity}.

Quasi-concavity does not imply condition \eqref{cond:C}, as the following example shows.
\begin{example}\label{ex:quasi_concave}
 Let $X=\Theta=[0,1]$, and consider the objective
 \begin{equation*}
 J(x,\theta) \coloneqq \Bigl(\frac{1}{2}-\theta\Bigr)\Bigl[\theta x+\Bigl(\frac{1}{2}-\theta\Bigr)x^{2}\Bigr],
 \end{equation*}
 so that $J_{x}(x,\theta) = \bigl(\frac{1}{2}-\theta\bigr)\bigl[\theta(1-x)+(1-\theta)x\bigr]$. Since the term in brackets is nonnegative, for every $\theta\in\Theta$, $x\mapsto J(x,\theta)$ is monotone, and thus quasi-concave. However, condition \eqref{cond:C} fails for every $F\in\mathcal{F}$. Indeed, $J_{x}(0,\theta)=\bigl(\frac{1}{2}-\theta\bigr)\theta$ is positive if $\theta\in(0,1/2)$ and negative if $\theta\in(1/2,1]$, so that $K(0,\,\cdot\,)$ is strictly decreasing on $[0,1/2]$ and strictly increasing on $[1/2,1]$. Hence, there exist $\theta,\theta'\in\Theta$ such that $\theta<1/2<\theta'$ and $K(0,\theta')=K(0,\theta)\geq K(0,t)$ for every $t\in[\theta,\theta']$. Since, for every $t\in\Theta$, $J_{x}(1,t)-J_{x}(0,t)=2\bigl(\frac{1}{2}-t\bigr)^{2}$, we also have $K(1,\theta)-K(1,\theta')>K(0,\theta)-K(0,\theta')=0$, so that $\bigl\{K(x,\,\cdot\,)\bigr\}_{x\in X}$ is not an IDO family.
\end{example}

\subsubsection{Properties of Solutions}\label{sec:properties_solutions}

\paragraph{First-order conditions} By \cref{thm:ironing_IDO}, under condition \eqref{cond:C}, every solution to \eqref{eqn:problem} maximizes the ironed objective at $\diff F$-almost every type. \citet[Lemmas~4.10 and~4.11]{Toikka2011} shows that, under his regularity conditions, when $x\mapsto J(x,\theta)$ is concave for every $\theta\in\Theta$, so is $x\mapsto \bar{J}(x,\theta)$, and its maximizers are characterized by first-order conditions. Under condition \eqref{cond:C}, the ironed objective need not be concave. The following proposition shows that first-order conditions still characterize its maximizers at every continuity type in the interior of $\Theta$.
\begin{proposition}\label{prop:pseudo_concavity}
 Suppose that condition \eqref{cond:C} holds. Then, for every $\theta\in\Theta$, $x\mapsto \bar{J}(x,\theta)$ is quasi-concave. Moreover, for every continuity type $\theta\in(\ubar{\theta},\bar{\theta})$, $x\mapsto \bar{J}(x,\theta)$ is continuously differentiable on $X$, with $\bar{J}_{x}(x,\theta)=\ir_F\bigl[J_x(x,\,\cdot\,)\bigr](\theta)$ for every $x\in X$, and it is \emph{pseudo-concave}, that is, for every $x,y\in X$,
 \begin{equation*}
 \bar{J}_{x}(x,\theta)(y-x) \leq 0 \implies \bar{J}(y,\theta) \leq \bar{J}(x,\theta).
 \end{equation*}
\end{proposition}
The proof of \cref{prop:pseudo_concavity} is in Appendix~\ref{app:proof_pseudo_concavity}. Pseudo-concavity implies that the first-order conditions for maximizing $\bar{J}(\,\cdot\,,\theta)$ are both necessary and sufficient \citep{Mangasarian1965}. Hence, under condition \eqref{cond:C}, for every continuity type $\theta\in(\ubar{\theta},\bar{\theta})$, an allocation level $x$ belongs to $X^{\star}(\theta)$ if and only if $\ir_F\bigl[J_x(x,\,\cdot\,)\bigr](\theta)$ is zero, or nonpositive and $x=0$, or nonnegative and $x=\bar{x}$.\footnote{Pseudo-concavity may fail at the endpoints of $\Theta$, for instance at $\theta=0$ when $X=\Theta=[0,1]$ and $J(x,\theta)=\theta x+x^{2}/2$. This is immaterial, because $F$ is continuous, so that the values of $\xi$ at the endpoints of $\Theta$ do not affect the value of the integral in \eqref{eqn:problem}.} Together with \cref{thm:ironing_IDO}, this shows that, when condition \eqref{cond:C} holds and $J_{x}(x,\,\cdot\,)$ is continuous for every $x\in X$, an allocation $\xi\in\mathcal{X}$ solves \eqref{eqn:problem} if and only if it has the pooling property and $\xi(\theta)$ satisfies these first-order conditions for $\diff F$-almost every $\theta\in\Theta$.\footnote{\Cref{prop:pseudo_concavity} also relates \cref{thm:ironing_IDO} to a result of \citet{ValenzuelaStookeyPoggi2026}. Their proof shows that $\xi_\star$ and $\xi^\star$ are optimal whenever the ironed objective is quasi-concave in the allocation level and its derivative crosses zero at most once \citep[Lemmas~15 and~16]{ValenzuelaStookeyPoggi2026}. For a differentiable function on an interval, these two properties together are equivalent to pseudo-concavity.}

\paragraph{Continuity of solutions} The following corollary shows that a solution to \eqref{eqn:problem} can be discontinuous at a continuity type in the interior of $\Theta$ only if quasi-concavity is not strict at this type.
\begin{corollary}\label{cor:continuity}
 Suppose that condition \eqref{cond:C} holds, and let $\xi$ be a solution to \eqref{eqn:problem} that is discontinuous at a continuity type $\theta\in(\ubar{\theta},\bar{\theta})$. Then $x\mapsto J(x,\theta)$ is constant on the interval between the left and right limits of $\xi$ at $\theta$. In particular, if $J_{x}(x,\,\cdot\,)$ is continuous for every $x\in X$ and $x\mapsto J(x,\theta)$ is strictly quasi-concave for every $\theta\in(\ubar{\theta},\bar{\theta})$, then every solution to \eqref{eqn:problem} is continuous on $(\ubar{\theta},\bar{\theta})$.
\end{corollary}
The proof of \cref{cor:continuity} is in Appendix~\ref{app:proof_continuity}. It uses condition \eqref{cond:C} only through \cref{prop:quasi_concavity}, so that the first claim of \cref{cor:continuity} holds whenever $x\mapsto J(x,\theta)$ is quasi-concave, and the second claim does not require condition \eqref{cond:C}.

\paragraph{Uniqueness of solutions} The following corollary shows that the solution to \eqref{eqn:problem} is essentially unique when the ratio $J_{x}(x,\theta)/a(x,\theta)$ in \cref{prop:sufficient} is strictly decreasing in~$x$.
\begin{corollary}\label{cor:uniqueness}
 Suppose that the assumption of \cref{prop:sufficient} holds for a function $a$ such that, for every $\theta\in\Theta$, $x\mapsto J_{x}(x,\theta)/a(x,\theta)$ is strictly decreasing. Then, for every $F\in\mathcal{F}$, any two solutions to \eqref{eqn:problem} coincide outside a countable set of types.
\end{corollary}
The proof of \cref{cor:uniqueness} is in Appendix~\ref{app:proof_uniqueness}.

For strictly concave objectives, \citet[Chapter~IV]{Rochet1986} and \citet[Section~4.2]{Toikka2011} show that the solution is unique and continuous at every interior type. \Cref{cor:continuity,cor:uniqueness} extend these properties beyond concavity.

\section{Implications for the Principal-Agent Problem}\label{sec:screening}

This section relates condition \eqref{cond:C} to the curvature conditions on which the literature relies to solve the quasi-linear principal-agent problem.

\subsection{The Quasi-Linear Principal-Agent Model}

\paragraph{Setup} A principal contracts with an agent who privately knows his type $\theta$, which is distributed according to $F$. When the agent receives $x$ and pays the transfer $\tau$, he obtains $v(x,\theta)-\tau$ and the principal obtains $\pi(x,\theta)+\rho\tau$, where $\rho>0$ is the value of revenue to the principal. In nonlinear pricing, for instance, $v_{x}(x,\theta)$ is the inverse demand of type $\theta$ \citep{MaskinRiley1984}. The agent may represent a unit mass of agents. Type $\theta$ can refuse to contract and receive his \emph{reservation utility} $u_{0}(\theta)$. Let $\mathcal{F}_{+}$ denote the set of cumulative distribution functions in $\mathcal{F}$ that are absolutely continuous and whose density is continuous and positive on $\Theta$. Throughout this section, I assume that $F\in\mathcal{F}_{+}$, and I let $f$ denote its density. I also assume that $\pi$ and $u_{0}$ are continuous, that the derivatives $\pi_{x}$, $v_{x}$, $v_{\theta}$, and $v_{x\theta}$ exist and are continuous on $X\times\Theta$, and that $v_{x\theta}(x,\theta)>0$ for every $(x,\theta)\in X\times\Theta$, so that a marginal increase in the allocation level is worth more to higher types.

\paragraph{The mechanism design problem} A \emph{mechanism} is a pair of Borel measurable functions $\xi\colon\Theta\to X$ and $\tau\colon\Theta\to\mathbb{R}$, which specify the allocation level and the transfer of every type. The principal solves
\begin{equation*}\label{eqn:PAP}
\begin{aligned}
 & \max_{(\xi,\tau)} \; \int_{\Theta}\Bigl[\pi\bigl(\xi(\theta),\theta\bigr)+\rho\tau(\theta)\Bigr] \, \diff F(\theta)
 \\
 & \text{s.t.} \quad
 \begin{aligned}[t]
 & \forall\,\theta,\theta'\in\Theta, & v\bigl(\xi(\theta),\theta\bigr)-\tau(\theta) & \geq v\bigl(\xi(\theta'),\theta\bigr)-\tau(\theta'), && \constraint{IC}{eqn:IC}
 \\
 & \forall\,\theta\in\Theta, & v\bigl(\xi(\theta),\theta\bigr)-\tau(\theta) & \geq u_{0}(\theta). && \constraint{IR}{eqn:IR}
 \end{aligned}
\end{aligned}
\tag{PA}
\end{equation*}

\paragraph{The reduced problem} For a mechanism $(\xi,\tau)$, let $u$ denote the agent's \emph{indirect utility function}, given by $u(\theta)\coloneqq v\bigl(\xi(\theta),\theta\bigr)-\tau(\theta)$, and let $\sigma(x,\theta)\coloneqq\pi(x,\theta)+\rho v(x,\theta)$ denote the \emph{surplus}. Under these assumptions, the incentive constraints \eqref{eqn:IC} hold if and only if $\xi$ is nondecreasing and $u$ satisfies the \emph{envelope formula}, that is, for every $\theta\in\Theta$, $u(\theta)=u(\ubar{\theta})+\int_{\ubar{\theta}}^{\theta}v_{\theta}\bigl(\xi(s),s\bigr) \, \diff s$ \citep[see][]{Rochet1987,MilgromSegal2002}. Substituting the envelope formula into the objective and integrating by parts shows that \eqref{eqn:PAP} is equivalent to
\begin{equation*}\label{eqn:PAP_reduced}
\begin{aligned}
 & \max_{(\xi,\ubar{u})} \; \int_{\Theta}\biggl[\sigma\bigl(\xi(\theta),\theta\bigr)-\frac{\rho\bigl(1-F(\theta)\bigr)}{f(\theta)}v_{\theta}\bigl(\xi(\theta),\theta\bigr)\biggr] \, \diff F(\theta)-\rho\ubar{u}
 \\
 & \text{s.t.} \quad
 \begin{aligned}[t]
 & \text{$\xi$ is nondecreasing,} && \constraint{M}{eqn:M}
 \\
 & \forall\,\theta\in\Theta, \quad \ubar{u}+\int_{\ubar{\theta}}^{\theta}v_{\theta}\bigl(\xi(s),s\bigr) \, \diff s \geq u_{0}(\theta), && \constraint{IR$'$}{eqn:IR_reduced}
 \end{aligned}
\end{aligned}
\tag{PA$'$}
\end{equation*}
in which $\ubar{u}$ stands for the utility of the lowest type. The integrand is called the \emph{virtual surplus}, whose last term subtracts the principal's cost of the information rents that the allocation level of type $\theta$ leaves to higher types.

\paragraph{The standard problem} The \emph{standard problem} is the case in which $\rho=1$, $u_{0}(\theta)=0$ for every $\theta\in\Theta$, and $v_{\theta}(x,\theta)\geq 0$ for every $(x,\theta)\in X\times\Theta$. Since $u$ is then nondecreasing, the participation constraints \eqref{eqn:IR_reduced} reduce to $\ubar{u}\geq 0$, which binds. Problem \eqref{eqn:PAP_reduced} thus reduces to problem \eqref{eqn:problem} with the virtual surplus as objective.

\paragraph{The generalized virtual surplus} More generally, let $\Lambda\colon\Theta\to[0,1]$ be a cumulative distribution function. Following \citet{Jullien2000}, for every $(x,\theta)\in X\times\Theta$, define the \emph{generalized virtual surplus} by
\begin{equation*}
 J^{\Lambda}(x,\theta) \coloneqq \sigma(x,\theta)-\frac{\rho\bigl(\Lambda(\theta)-F(\theta)\bigr)}{f(\theta)}v_{\theta}(x,\theta).
\end{equation*}
It reduces to the virtual surplus when $\Lambda(\theta)=1$ for every $\theta\in\Theta$, that is, when $\Lambda$ puts all its mass on the lowest type. In general, $\rho\bigl(1-\Lambda(\theta)\bigr)$ is the value that the principal attaches to the rents of the types above $\theta$, so that the net cost of these rents is $\rho\bigl(\Lambda(\theta)-F(\theta)\bigr)$, which may be negative.

The function $\Lambda$ has three interpretations. First, the reservation utility may depend on the type \citep{LewisSappington1989,MaggiRodriguezClare1995,Jullien2000}. The participation constraints \eqref{eqn:IR_reduced} may then bind at any type. \citet{Jullien2000} shows that, under either of the two curvature conditions that he considers (conditions \eqref{cond:CVQ} and \eqref{cond:CVU} below), an optimal allocation must maximize the Lagrangian of problem \eqref{eqn:PAP_reduced} for some $\Lambda$, where $\rho\Lambda(\theta)$ is the cumulative Lagrange multiplier on this continuum of constraints up to type $\theta$. This amounts to solving problem \eqref{eqn:problem} with objective $J^{\Lambda}$. In this interpretation, $\Lambda$ is determined together with the allocation, and it need not be continuous. The results above then characterize the allocations that maximize the Lagrangian for a given $\Lambda$. Such an allocation is optimal if the participation constraints \eqref{eqn:IR_reduced} hold, with equality at $\diff\Lambda$-almost every type, for some utility of the lowest type.

Second, the principal may be a designer who adds to his payoff the utility of the agent, weighted by $\rho$ times the \emph{welfare weights} of the types, as in \citet{Spence1977} and \citet{Wilson1993}. I assume that the welfare weights average at most one, so that the designer does not gain from lowering the transfers of all types by the same amount. I represent the welfare weights by $\Lambda$, so that, for every $\theta\in\Theta$, $1-\Lambda(\theta)$ is the total welfare weight of the types above $\theta$. When the participation constraints \eqref{eqn:IR_reduced} reduce to that of the lowest type, the designer solves problem \eqref{eqn:problem} with objective $J^{\Lambda}$. Most of the literature assumes that the welfare weights have a density with respect to $F$ \citep[see][]{LedyardPalfrey1999,LedyardPalfrey2007,DworczakKominersAkbarpour2021,AkbarpourDworczakKominers2024}.

Third, the agent may contract before learning his type, which he believes to be distributed according to $\Lambda$, as in \citet{Grubb2009}. His ex ante participation constraint requires that his expected utility under this belief be at least his reservation utility. It replaces the constraints \eqref{eqn:IR}, and the principal solves problem \eqref{eqn:problem} with objective $J^{\Lambda}$.

\paragraph{The aggregate marginal objective} In all three interpretations, I take $\Lambda$ as given, and I consider problem \eqref{eqn:problem} with objective $J^{\Lambda}$, which satisfies the regularity conditions of \cref{sec:problem}. Its continuity types are the types at which $\Lambda$ is continuous. For every $(x,\theta)\in X\times\Theta$, the marginal objective is
\begin{equation*}
 J^{\Lambda}_{x}(x,\theta) = \sigma_{x}(x,\theta)-\frac{\rho\bigl(\Lambda(\theta)-F(\theta)\bigr)}{f(\theta)}v_{x\theta}(x,\theta).
\end{equation*}
An integration by parts shows that, for every $(x,\theta)\in X\times\Theta$, the aggregate marginal objective \eqref{eqn:AMO} of $J^{\Lambda}$ is
\begin{align*}
 K(x,\theta) ={} & \int_{\theta}^{\bar{\theta}}\pi_{x}(x,s)\,\diff F(s)+\rho\bigl(1-F(\theta)\bigr)v_{x}(x,\theta)
 \\
 & +\rho\int_{(\theta,\bar{\theta}]}\bigl[v_{x}(x,s)-v_{x}(x,\theta)\bigr]\,\diff \Lambda(s).
\end{align*}
In nonlinear pricing, $K(x,\theta)$ is the principal's payoff from selling the marginal unit at $x$ to the types above $\theta$ at type $\theta$'s marginal willingness to pay, $v_{x}(x,\theta)$. The first term is the direct payoff of the principal, the second is the value of the revenue, and the third is the value that he attaches to the rents of these types. The function $K$ extends to any $\Lambda$ the two functions that \citet{NoldekeSamuelson2007} maximize with respect to the type.\footnote{With $\rho=1$, the functions defined by equations~(16) and~(24) of \citet{NoldekeSamuelson2007} are $K(x,\,\cdot\,)$ when $\Lambda$ puts all its mass on the lowest type and, up to a term that does not depend on the type, when $\Lambda$ puts all its mass on the highest type. The function that \citet[Online Appendix~B.1]{CorraoFlynnSastry2023} maximize is the former.} With \emph{private values}, that is, when $\pi(x,\theta)=-c(x)$ does not depend on the type, we can let $\rho=1$ without loss of generality, by rescaling $c$. The first two terms then equal $\bigl(1-F(\theta)\bigr)\bigl[v_{x}(x,\theta)-c'(x)\bigr]$, the mass of types that buy the marginal unit at $x$ times the margin on this unit. In the standard problem, the third term is zero, and the marginal objective is the corresponding marginal revenue net of marginal cost \citep{MussaRosen1978,BulowRoberts1989}. With welfare weights, for every $(x,\theta)\in X\times\Theta$ such that $\theta<\bar{\theta}$,
\begin{equation*}
 K(x,\theta)=\gamma(\theta)\bigl(1-F(\theta)\bigr)\bigl[v_{x}(x,\theta)-c'(x)\bigr]+\int_{(\theta,\bar{\theta}]}\bigl[v_{x}(x,s)-c'(x)\bigr]\,\diff \Lambda(s),
\end{equation*}
where $\gamma(\theta)\coloneqq\bigl(\Lambda(\theta)-F(\theta)\bigr)/\bigl(1-F(\theta)\bigr)$ is the \emph{Ramsey number} of \citet[Sections~5.1 and~8.2]{Wilson1993}, that is, one minus the average welfare weight of the types above $\theta$. The first term weights profit by $\gamma(\theta)$, the net value per buyer of a one-dollar increase in the marginal price at $x$ when the set of buyers is held fixed. The integral adds the surplus generated by each sale, weighted by the buyer's own welfare weight. In the standard problem, $\gamma(\theta)=1$ and only profit matters. With unit welfare weights, $\gamma(\theta)=0$ and only surplus matters.

In the standard problem, \citet{Wilson1993} sets the price of each marginal unit using the demand profile, which gives the mass of types that buy each marginal unit at each price, and \citet{JohnsonMyatt2003} choose the sales volume of each marginal unit, here $1-F(\theta)$. Ironing replaces the profit from each marginal unit by the smallest concave function of the sales volume that lies above it, as in \citet{Wilson1988}, \citet{BulowRoberts1989}, and \citet{LoertscherMuir2022}.

\subsection{A Taxonomy of Curvature Conditions}

When $J^{\Lambda}_{x}(x,\theta)$ is nondecreasing in $\theta$ for every $x\in X$, the constraint \eqref{eqn:M} does not bind, and problem \eqref{eqn:problem} with objective $J^{\Lambda}$ is solved by maximizing $J^{\Lambda}$ type by type, whatever its curvature. In the standard problem, regularity conditions on $F$ are meant to make the marginal virtual surplus nondecreasing in the type. When the constraint \eqref{eqn:M} binds, I identify four standard curvature conditions that have been used to solve problem \eqref{eqn:problem} with objective $J^{\Lambda}$. The first two bear on the generalized virtual surplus, and thus involve $F$ and $\Lambda$, whereas the last two bear on preferences alone.

\paragraph{Concavity in the allocation level} Condition \eqref{cond:CVQ} holds if, for every $\theta\in\Theta$,
\begin{equation*}\label{cond:CVQ}
 \text{$x\mapsto J^{\Lambda}(x,\theta)$ is concave.} \tag{CVQ}
\end{equation*}
It is the condition under which \citet{MussaRosen1978}, \citet{GuesnerieLaffont1984}, \citet[Chapter~IV]{Rochet1986}, \citet{NoldekeSamuelson2007}, and \citet{Toikka2011} solve problem \eqref{eqn:problem}, the first four in its strict form. In the standard problem, it holds when $\pi(x,\theta)$ and $v(x,\theta)$ are concave in $x$ and $v_{\theta}(x,\theta)$ is convex in $x$, which is the textbook assumption \citetext{\citealp[Section~7.3]{FudenbergTirole1991}; \citealp[Section~2.10]{LaffontMartimort2002}; \citealp[Section~2.3, footnote~27]{Salanie2005}}.\footnote{\citet[Section~2.3]{BoltonDewatripont2005} assume the strict concavity of the virtual surplus directly.} I borrow the name CVQ from \citet{Jullien2000}. As he notes \citetext{p.~23}, the requirement that condition \eqref{cond:CVQ} hold for every $\Lambda$ is a ``very stringent'' one, because it restricts $F$. Since $J^{\Lambda}(x,\theta)$ is affine in $\Lambda(\theta)$, condition \eqref{cond:CVQ} holds for every $\Lambda$ if and only if it holds both when $\Lambda$ puts all its mass on the lowest type and when $\Lambda$ puts all its mass on the highest type. If this condition is to hold for every $F\in\mathcal{F}_{+}$ as well, $v_{\theta}$ must be affine in $x$ \citep[footnote~9]{Jullien2000}.

\paragraph{Single crossing of the aggregate marginal objective} Condition \eqref{cond:SC} holds if $J^{\Lambda}$ is twice differentiable in $x$, with a bounded second derivative $J^{\Lambda}_{xx}$, and if, for every $x\in X$ and $\theta,\theta'\in\Theta$ such that $\theta<\theta'$,
\begin{equation*}\label{cond:SC}
 \int_{\theta}^{\theta'}J^{\Lambda}_{x}(x,s)\,\diff F(s)\geq 0 \implies \int_{\theta}^{\theta'}J^{\Lambda}_{xx}(x,s)\,\diff F(s)<0. \tag{AMO-SC}
\end{equation*}
That is, wherever the marginal objective aggregated over an interval of types is nonnegative, its derivative with respect to the allocation level is negative, so that it changes sign at most once, from positive to negative. Appendix~\ref{app:proof_screening} shows that this condition orders the functions $K(x,\,\cdot\,)$ by the single crossing property of \citet{MilgromShannon1994}, which implies the IDO \citep{QuahStrulovici2009}. Condition \eqref{cond:SC} is due to \citet[Assumption~6]{MaskinRiley1984}. In their nonlinear pricing problem, they assume that the virtual surplus of every type is strictly quasi-concave in the allocation level, and condition \eqref{cond:SC} extends this requirement to the virtual surplus aggregated over any interval of types. They use it to show that the allocation that their bunching procedure constructs is optimal. For a given $(F,\Lambda)$, neither condition \eqref{cond:CVQ} nor condition \eqref{cond:SC} implies the other.

\paragraph{Nondecreasing price elasticity} Condition \eqref{cond:NPE} holds if $v_{x}(x,\theta)>0$ for every $(x,\theta)\in X\times\Theta$ and if, for every $x,x'\in X$ and $\theta,\theta'\in\Theta$ such that $x<x'$ and $\theta\leq\theta'$,
\begin{equation*}\label{cond:NPE}
 \frac{v_{x}(x',\theta')}{v_{x}(x,\theta')}\geq\frac{v_{x}(x',\theta)}{v_{x}(x,\theta)},
 \qquad
 \frac{\pi_{x}(x',\theta)}{v_{x}(x',\theta)}\leq\frac{\pi_{x}(x,\theta)}{v_{x}(x,\theta)}. \tag{NPE}
\end{equation*}
The first inequality, due to \citet[Assumption~3]{MaskinRiley1984}, states that $(x,\theta)\mapsto v_{x}(x,\theta)$ is log-supermodular. In nonlinear pricing, it means that the price elasticity of demand at a given quantity is nondecreasing in the type, hence the name that they give it. I add the second inequality to allow for a general payoff of the principal. It holds in their problem, where the marginal cost is constant and $v(x,\theta)$ is concave in $x$. In this problem, \citet[p.~186]{MaskinRiley1984} note that the first inequality makes the virtual surplus of every type strictly quasi-concave in the allocation level. If, in addition, the marginal cost is positive and $v(x,\theta)$ is strictly concave in $x$, condition \eqref{cond:NPE} implies condition \eqref{cond:SC} for every $F\in\mathcal{F}_{+}$.

\paragraph{Concavity in the indirect utility function} Condition \eqref{cond:CVU} holds if, for every $x,x'\in X$ and $\theta,\theta'\in\Theta$ such that $x<x'$ and $\theta\leq\theta'$,
\begin{equation*}\label{cond:CVU}
 \frac{v_{x\theta}(x',\theta')}{v_{x\theta}(x,\theta')}\geq\frac{v_{x\theta}(x',\theta)}{v_{x\theta}(x,\theta)},
 \qquad
 \frac{\sigma_{x}(x',\theta)}{v_{x\theta}(x',\theta)}\leq\frac{\sigma_{x}(x,\theta)}{v_{x\theta}(x,\theta)}. \tag{CVU}
\end{equation*}
This condition and its name are due to \citet{Jullien2000}, who states it in differential form, with a strict second inequality. It arises when the indirect utility function, instead of the allocation, is taken as the choice variable of the principal, which turns problem \eqref{eqn:PAP} into a problem of the calculus of variations over implementable indirect utility functions \citep[see, for instance,][]{Mirrlees1971,RochetChone1998,Carlier2001,DaskalakisDeckelbaumTzamos2017}.\footnote{Following \citet{Carlier2001}, the implementable indirect utility functions are the \emph{$v$-convex} functions that are no smaller than $u_{0}$, where a function is $v$-convex if it is the pointwise supremum of functions of the form $\theta\mapsto v(x,\theta)-\tau$, with $(x,\tau)\in X\times\mathbb{R}$. When $v(x,\theta)=\theta x$, these are the convex functions whose slopes lie in $X$.} Indeed, by the envelope formula, for almost every $\theta\in\Theta$, $u'(\theta)=v_{\theta}\bigl(\xi(\theta),\theta\bigr)$, so that the marginal indirect utility determines the allocation, because $v_{\theta}(x,\theta)$ is strictly increasing in $x$. As \citet{Jullien2000} explains, the first part of condition \eqref{cond:CVU} ensures that the set of implementable indirect utility functions is convex. Its second part states that the surplus $\sigma(x,\theta)$ is a concave function of the marginal indirect utility $v_{\theta}(x,\theta)$, which ensures that the objective of the principal is concave in the indirect utility function. The first part of condition \eqref{cond:CVU} is the one-dimensional case of the \emph{non-negative cross-curvature} condition, which \citet{FigalliKimMcCann2011} show to be necessary and sufficient for the convexity of the set of implementable indirect utility functions when types and allocation levels are multidimensional.\footnote{Under their regularity conditions, Lemma~4.3 of \citet{FigalliKimMcCann2011} implies that, in one dimension, $v$ is non-negatively cross-curved if and only if $v_{x\theta}$ is log-supermodular.} As \citet{Sandmann2025} notes, the second part of condition \eqref{cond:CVU} is his \emph{continuous screening condition}. He shows that, under its strict form, the optimal allocations in problem \eqref{eqn:PAP} are continuous when $\rho=1$ and $\Lambda$ puts all its mass on $\ubar{\theta}$. For a given $(F,\Lambda)$, neither condition \eqref{cond:CVU} nor condition \eqref{cond:CVQ} implies the other. When $v_{x\theta}$ is independent of $x$, as in $v(x,\theta)=\theta x$ \citep{MussaRosen1978,Myerson1981}, both reduce to concavity of the surplus in $x$.

\subsection{Condition \texorpdfstring{(\hyperref[cond:C]{AMO-IDO})}{(AMO-IDO)} Rules Them All}

\begin{proposition}\label{prop:screening}
 Suppose that one of the following holds.
 \begin{enumerate}[(i)]
 \item Condition \eqref{cond:CVQ} holds.
 \item Condition \eqref{cond:SC} holds.
 \item Condition \eqref{cond:NPE} holds, and $\Lambda(\theta)\geq F(\theta)$ for every $\theta\in\Theta$.
 \item Condition \eqref{cond:CVU} holds.
 \end{enumerate}
 Then condition \eqref{cond:C} holds for the generalized virtual surplus $J^{\Lambda}$, and hence so do the conclusions of \cref{thm:ironing_IDO}.
\end{proposition}
The proof of \cref{prop:screening} is in Appendix~\ref{app:proof_screening}. Cases~(iii) and (iv) follow from \cref{prop:sufficient}, applied with $a(x,\theta)=v_{x}(x,\theta)$ and with $a(x,\theta)=v_{x\theta}(x,\theta)$, respectively. In case~(iii), condition \eqref{cond:NPE} makes $\pi(x,\theta)$ concave and $v_{\theta}(x,\theta)$ convex in $v(x,\theta)$, so that $J^{\Lambda}(x,\theta)$ is concave in $v(x,\theta)$ when $\Lambda(\theta)\geq F(\theta)$. This restriction means that the net cost of the rents of the types above $\theta$ is nonnegative. With welfare weights, it means that the Ramsey number $\gamma(\theta)$ is nonnegative for every $\theta<\bar{\theta}$, that is, that the average welfare weight of the types above $\theta$ is at most one. This holds in the standard problem and for nonincreasing welfare weights with overall average at most one \citep[see, for instance,][]{DworczakKominersAkbarpour2021,AkbarpourDworczakKominers2024}. In case~(iv), $\sigma(x,\theta)$ is concave in the marginal indirect utility $v_{\theta}(x,\theta)$ and the last term of $J^{\Lambda}(x,\theta)$ is linear in it, so that $J^{\Lambda}(x,\theta)$ is concave in $v_{\theta}(x,\theta)$ whatever $F$ and $\Lambda$.

Among these four conditions, condition \eqref{cond:CVU} is the only one that bears on preferences alone and suffices for ironing without a restriction on $\Lambda$. \citet[p.~23]{Jullien2000} calls it more robust because it is independent of $F$. The following proposition shows that it is also necessary for condition \eqref{cond:C} to hold regardless of $F$ and $\Lambda$.
\begin{proposition}\label{prop:converse}
 Condition \eqref{cond:C} holds for the generalized virtual surplus $J^{\Lambda}$ for every $F\in\mathcal{F}_{+}$ and every cumulative distribution function $\Lambda$ if and only if condition \eqref{cond:CVU} holds.
\end{proposition}
The proof of \cref{prop:converse} is also in Appendix~\ref{app:proof_screening}. The second part of condition \eqref{cond:CVU} is necessary by \cref{prop:quasi_concavity}, because the coefficient of $v_{\theta}(x,\theta)$ in $J^{\Lambda}(x,\theta)$ takes every nonzero real value as $F$ and $\Lambda$ vary. For the first part, the proof takes $\Lambda$ concentrated on a single type and a density of $F$ that is small around this type, so that $K$ is driven by the information rents.

If condition \eqref{cond:CVU} holds and $\sigma_x/v_{x\theta}$ is strictly decreasing in $x$ at each type, any two solutions coincide outside a countable set of types, and each is continuous at every interior type where $\Lambda$ is continuous (\cref{cor:uniqueness,cor:continuity}). With type-dependent reservation utilities, \citet[Theorems~3 and~4]{Jullien2000} obtains the continuity of the optimal allocation and, under his version of condition \eqref{cond:CVU}, its uniqueness.

\paragraph{Stochastic mechanisms} The curvature conditions also bear on the restriction to deterministic mechanisms. A stochastic mechanism assigns to every type a lottery over allocation levels, which may relax the incentive constraints. Under the textbook assumption, replacing every lottery by its mean raises the surplus and lowers the information rents \citetext{\citealp[pp.~306--307]{FudenbergTirole1991}; \citealp[Section~2.13]{LaffontMartimort2002}}. \citet{Strausz2006} shows that this argument does not rule out gains from stochastic mechanisms, because the mean allocation level need not be nondecreasing in the type. In his example, the optimal deterministic mechanism involves bunching, and a stochastic mechanism does strictly better.

Under the two conditions that bear on preferences alone, the restriction to deterministic mechanisms is known to be without loss in several settings. Under the first inequality in condition \eqref{cond:NPE}, higher types are no more averse to risk in the allocation level, and \citet{MaskinRiley1984} state that the principal then does not gain from stochastic mechanisms in nonlinear pricing.\footnote{The proof, published in \citet[Proposition~8]{MaskinRiley1989}, imposes a condition on the type distribution under which a nondecreasing allocation maximizes the virtual surplus type by type.} \citet{Hellwig2007} proves an analogous result for optimal income taxation. \citet{Yang2026} does so in versions of the standard problem under the strict form of this inequality, and his Corollary~2 obtains the optimal allocation by selecting maximizers of $K(x,\,\cdot\,)$ that are nondecreasing in $x$.

As \citet{Jullien2000} explains, with type-dependent reservation utilities, insuring a higher type may make his allocation level and transfer more attractive to lower types. Proposition~8 of \citet{Jullien2000} shows that his version of condition \eqref{cond:CVU} rules out gains from randomizing allocation levels conditional on trade, holding each type's participation probability fixed. His argument extends to the weak form of this condition used here. For each reported type $\theta$, choose the deterministic allocation level that preserves the expected value of $v_{\theta}(x,\theta)$, and adjust the transfer to preserve truthful utility. The first part of condition \eqref{cond:CVU} ensures that this replacement does not raise the payoff from any misreport. The second ensures that it does not lower the surplus. Allowing lotteries over allocation levels therefore yields no gain over the optimal deterministic mechanism characterized by ironing.

\section{The Proof of \texorpdfstring{\cref{thm:ironing_IDO}}{Theorem 1}}\label{sec:proof}

We first recast problem \eqref{eqn:problem} as a problem over inverse allocations (\cref{sec:inverse_formulation}). We then solve this problem under condition \eqref{cond:C} and relate its value to the ironed objective (\cref{sec:proof_part_i}). Finally, we characterize the solutions (\cref{sec:proof_part_ii}).

\subsection{The Inverse Formulation}\label{sec:inverse_formulation}

The \emph{inverse allocation} of $\xi\in\mathcal{X}$ is its generalized inverse $\xi^{-1}\colon X\to\Theta$, given, for every $x\in X$, by
\begin{equation*}
 \xi^{-1}(x) \coloneqq \inf\bigl\{\theta \in \Theta \bigm\vert \xi(\theta) \geq x \bigr\},
\end{equation*}
with the convention $\inf \varnothing = \bar{\theta}$. For every $x\in X$, $\xi^{-1}(x)$ is the infimum of the types that receive at least $x$, which we call the \emph{cutoff type} of $x$. Every inverse allocation is nondecreasing, and thus belongs to the set
\begin{equation*}
 \mathcal{T} \coloneqq \bigl\{\vartheta \colon X \to \Theta \bigm\vert \text{$\vartheta$ is nondecreasing}\bigr\}.
\end{equation*}

The next lemma lets us recast problem \eqref{eqn:problem} as an optimization problem over $\mathcal{T}$, in which the aggregate marginal objective $K$ takes the place of the objective $J$.
\begin{lemma}\label{lem:inv_ass}
 The following two claims hold:
 \begin{enumerate}[(i)]
 \item For every $\xi \in \mathcal{X}$,
 \begin{equation*}
 \int_{\Theta} \Bigl[ J\bigl(\xi(\theta),\theta\bigr) - J(0,\theta) \Bigr] \, \diff F(\theta) = \int_{X} K\bigl(x,\xi^{-1}(x)\bigr) \, \diff x.
 \end{equation*}
 \item For every $\vartheta\in\mathcal{T}$, there exists $\xi\in \mathcal{X}$ such that $\xi^{-1}(x) = \vartheta(x)$ for all but countably many $x\in X$.
 \end{enumerate}
\end{lemma}

The proof of \cref{lem:inv_ass} is in Appendix~\ref{app:proof_inv_ass}. Changing the order of integration gives the identity in part~(i), which extends Lemma~3 of \citet{NoldekeSamuelson2007} to a general objective $J$.\footnote{\citet[equation~(4.9)]{Toikka2011} uses the same change in the order of integration for the difference between the objective and the ironed objective.}

Consider the auxiliary problem
\begin{equation*}\label{eqn:aux_problem}
 \max_{\vartheta\in \mathcal{T}} \, \int_{X} K\bigl(x,\vartheta(x)\bigr) \, \diff x. \tag{P$'$}
\end{equation*}
By \cref{lem:inv_ass}(i), subtracting $\int_{\Theta}J(0,\theta)\,\diff F(\theta)$ from the objective in \eqref{eqn:problem} at $\xi$ gives the objective in \eqref{eqn:aux_problem} at $\xi^{-1}$. By part~(ii), every $\vartheta\in\mathcal{T}$ agrees almost everywhere with an inverse allocation. Hence, $\xi\in\mathcal{X}$ solves \eqref{eqn:problem} if and only if $\xi^{-1}$ solves \eqref{eqn:aux_problem}.

\subsection{Proof of Part~(i)}\label{sec:proof_part_i}

\paragraph{The auxiliary problem} We now use \cref{lem:sso} to solve problem \eqref{eqn:aux_problem} under condition \eqref{cond:C}. For every $x\in X$, recall that $\Theta^{\star}(x)$ is the set of maximizers of $K(x,\,\cdot\,)$, and define
\begin{equation*}
 K^{\star}(x) \coloneqq \max_{\theta \in \Theta} \, K(x,\theta).
\end{equation*}
The function $K$ is jointly continuous on $X\times\Theta$. Since $J_{x}$ is bounded and $F$ is continuous, $\theta\mapsto K(x,\theta)$ is continuous for every $x\in X$. Moreover, for every $x,x'\in X$,
\begin{equation*}
 \sup_{\theta\in\Theta} \, \bigl\lvert K(x',\theta)-K(x,\theta)\bigr\rvert \leq \int_{\Theta} \bigl\lvert J_{x}(x',t)-J_{x}(x,t)\bigr\rvert \, \diff F(t),
\end{equation*}
and the right-hand side converges to zero as $x'\to x$ by the bounded convergence theorem, because $y\mapsto J_{x}(y,\theta)$ is continuous for every $\theta\in\Theta$ and $J_{x}$ is bounded. Hence, $K^{\star}$ is continuous, and, for every $x\in X$, $\Theta^{\star}(x)$ is compact, so that it has a smallest and a largest element, which we denote by
\begin{equation*}
 \vartheta_{\star}(x) \coloneqq \min \Theta^{\star}(x), \qquad \vartheta^{\star}(x) \coloneqq \max \Theta^{\star}(x).
\end{equation*}

\begin{lemma}\label{lem:sol_aux}
 Suppose that condition \eqref{cond:C} holds.
 \begin{enumerate}[(i)]
 \item The value of problem \eqref{eqn:aux_problem} is obtained by maximizing $K(x,\,\cdot\,)$ at every allocation level:
 \begin{equation*}
 \max_{\vartheta \in \mathcal{T}} \; \int_{X} K\bigl(x,\vartheta(x)\bigr) \, \diff x = \int_{X} K^{\star}(x) \, \diff x.
 \end{equation*}
 \item A function $\vartheta\in\mathcal{T}$ solves \eqref{eqn:aux_problem} if and only if $\vartheta(x)\in\Theta^{\star}(x)$ for almost every $x\in X$. Moreover, $\vartheta_{\star}$ and $\vartheta^{\star}$ are nondecreasing, and thus solve \eqref{eqn:aux_problem}.
 \end{enumerate}
\end{lemma}
\begin{proof}[Proof of \cref{lem:sol_aux}]
 We first show that $\vartheta_{\star}$ and $\vartheta^{\star}$ are nondecreasing. Let $x,x'\in X$ be such that $x<x'$. By \cref{lem:sso}, $\Theta^{\star}(x')$ dominates $\Theta^{\star}(x)$ in the strong set order. In particular, $\min\bigl\{\vartheta_{\star}(x),\vartheta_{\star}(x')\bigr\}\in\Theta^{\star}(x)$ and $\max\bigl\{\vartheta^{\star}(x),\vartheta^{\star}(x')\bigr\}\in\Theta^{\star}(x')$, so that $\vartheta_{\star}(x)\leq\vartheta_{\star}(x')$ and $\vartheta^{\star}(x)\leq\vartheta^{\star}(x')$.

 Next, let $\vartheta\in\mathcal{T}$. Since $\vartheta$ is nondecreasing, it is Borel measurable, and since $K$ is continuous, the function $x\mapsto K\bigl(x,\vartheta(x)\bigr)$ is bounded and measurable. Moreover, $K\bigl(x,\vartheta(x)\bigr)\leq K^{\star}(x)$ for every $x\in X$, with equality if and only if $\vartheta(x)\in\Theta^{\star}(x)$. Hence, $\int_{X}K\bigl(x,\vartheta(x)\bigr)\,\diff x\leq\int_{X}K^{\star}(x)\,\diff x$, with equality if and only if $\vartheta(x)\in\Theta^{\star}(x)$ for almost every $x\in X$, because the integral of a nonnegative function is zero if and only if this function is zero almost everywhere. Since $\vartheta_{\star}$ and $\vartheta^{\star}$ belong to $\mathcal{T}$ and take values in $\Theta^{\star}(x)$ at every $x\in X$, equality holds for them, which proves part~(i). Part~(ii) then follows from the equality case.
\end{proof}

By \cref{lem:inv_ass,lem:sol_aux}, under condition \eqref{cond:C},
\begin{equation}\label{eqn:value_inverse}
 \max_{\xi\in\mathcal{X}} \int_{\Theta} J\bigl(\xi(\theta),\theta\bigr) \, \diff F(\theta) = \int_{\Theta} J(0,\theta) \, \diff F(\theta) + \int_{X} K^{\star}(x) \, \diff x.
\end{equation}
Since $\xi\in\mathcal{X}$ solves \eqref{eqn:problem} if and only if $\xi^{-1}$ solves \eqref{eqn:aux_problem}, \cref{lem:sol_aux}(ii) implies that an allocation $\xi\in\mathcal{X}$ solves \eqref{eqn:problem} if and only if $\xi^{-1}(x)\in\Theta^{\star}(x)$ for almost every $x\in X$. It remains to relate this value to the ironed objective. We show that, whether or not condition \eqref{cond:C} holds, the expected pointwise maximum of the ironed objective lies between the value of \eqref{eqn:problem} and the right-hand side of \eqref{eqn:value_inverse}. The lower bound is due to \citet[Lemma~4.12]{Toikka2011}, whose proof does not use concavity. Under condition \eqref{cond:C}, these two bounds coincide, which yields part~(i) of \cref{thm:ironing_IDO}.

\paragraph{The ironed objective} The next lemma gives nondecreasing pointwise maximizers of $\bar{J}$ without condition \eqref{cond:C}.
\begin{lemma}\label{lem:ironed_objective}
 The following two claims hold:
 \begin{enumerate}[(i)]
 \item The function $(x,\theta)\mapsto\ir_F\bigl[J_x(x,\,\cdot\,)\bigr](\theta)$ is bounded and jointly measurable on $X\times\Theta$.
 \item The ironed objective $\bar{J}$ has increasing differences, that is, for every $x,x'\in X$ and $\theta,\theta'\in\Theta$ such that $x<x'$ and $\theta<\theta'$,
 \begin{equation*}
 \bar{J}(x',\theta')-\bar{J}(x,\theta') \geq \bar{J}(x',\theta)-\bar{J}(x,\theta).
 \end{equation*}
 Consequently, $\xi_\star$ and $\xi^\star$ are nondecreasing.
 \end{enumerate}
\end{lemma}

\Cref{lem:ironed_objective} is the counterpart of Lemmas~4.9 and~4.10 in \citet{Toikka2011} under the weaker regularity conditions of this paper. Its proof is in Appendix~\ref{app:proof_ironed_objective}.

To compare the values of the original and ironed objectives, we first compare their aggregate marginal objectives $K$ and $\bar{K}$ (see \cref{sec:pooling}). For every $(x,\theta)\in X\times\Theta$,
\begin{equation}\label{eqn:ironing_bounds}
 K(x,\theta) \leq \bar{K}(x,\theta) \leq K^{\star}(x).
\end{equation}
Fix $x\in X$, and let $\Phi$ be the function defined in \cref{sec:ironing_operator} for $\varphi=J_x(x,\,\cdot\,)$ and $W=F$, that is, $\Phi(p)=\int_0^p J_x\bigl(x,F^{-1}(q)\bigr)\,\diff q$ for every $p\in[0,1]$. By the definition \eqref{eqn:AMO} of $K$ and the change of variable $q=F(t)$, for every $\theta\in\Theta$,
\begin{equation}\label{eqn:K_quantile}
 K(x,\theta) = \int_{F(\theta)}^{1} J_x\bigl(x,F^{-1}(q)\bigr) \, \diff q = \Phi(1)-\Phi\bigl(F(\theta)\bigr).
\end{equation}
For $\bar{K}$, the same change of variable gives an integral of the right-hand derivative of $\co[\Phi]$, since $\ir_F\bigl[J_x(x,\,\cdot\,)\bigr](t)=\partial_+\co[\Phi]\bigl(F(t)\bigr)$ for $t<\bar{\theta}$. As $\co[\Phi]$ is Lipschitz, integration gives
\begin{equation}\label{eqn:Kbar_quantile}
 \bar{K}(x,\theta) = \int_{F(\theta)}^{1} \partial_+\co[\Phi](q) \, \diff q = \Phi(1)-\co[\Phi]\bigl(F(\theta)\bigr),
\end{equation}
where the last equality holds because $\co[\Phi](1)=\Phi(1)$. The first inequality in \eqref{eqn:ironing_bounds} then follows from \eqref{eqn:K_quantile} and \eqref{eqn:Kbar_quantile}, since $\co[\Phi]\leq\Phi$ on $[0,1]$. For the second inequality, the constant function equal to $\min_{p\in[0,1]}\Phi(p)$ is a convex minorant of $\Phi$, so that $\co[\Phi]\geq\min_{p\in[0,1]}\Phi(p)$ on $[0,1]$. Hence, by \eqref{eqn:K_quantile} and \eqref{eqn:Kbar_quantile},
\begin{equation*}
 \bar{K}(x,\theta) \leq \Phi(1)-\min_{p\in[0,1]}\Phi(p) = \max_{s\in\Theta} \, \Bigl[\Phi(1)-\Phi\bigl(F(s)\bigr)\Bigr] = \max_{s\in\Theta} \, K(x,s) = K^{\star}(x),
\end{equation*}
where the first equality holds because $F$ is a bijection from $\Theta$ to $[0,1]$.

Since $\bar{J}(x,\theta)-J(0,\theta)=\int_0^x \ir_F\bigl[J_x(y,\,\cdot\,)\bigr](\theta)\,\diff y$ by definition, and the function $(x,\theta)\mapsto\ir_F\bigl[J_x(x,\,\cdot\,)\bigr](\theta)$ is bounded and jointly measurable by \cref{lem:ironed_objective}(i), the proof of \cref{lem:inv_ass}(i) applies verbatim with $\ir_F\bigl[J_x(x,\,\cdot\,)\bigr](\theta)$ in place of $J_x(x,\theta)$. Hence, for every $\xi\in\mathcal{X}$,
\begin{equation}\label{eqn:inv_ass_ironed}
 \int_{\Theta} \Bigl[ \bar{J}\bigl(\xi(\theta),\theta\bigr) - J(0,\theta) \Bigr] \, \diff F(\theta) = \int_{X} \bar{K}\bigl(x,\xi^{-1}(x)\bigr) \, \diff x.
\end{equation}

\paragraph{The three inequalities} Let $\xi\in\mathcal{X}$. Whether or not condition \eqref{cond:C} holds,
\begin{equation}\label{eqn:chain_xi}
\begin{aligned}
 \int_{\Theta} J\bigl(\xi(\theta),\theta\bigr) \, \diff F(\theta)
 &= \int_{\Theta} J(0,\theta) \, \diff F(\theta) + \int_{X} K\bigl(x,\xi^{-1}(x)\bigr) \, \diff x
 \\
 &\leq \int_{\Theta} J(0,\theta) \, \diff F(\theta) + \int_{X} \bar{K}\bigl(x,\xi^{-1}(x)\bigr) \, \diff x
 \\
 &= \int_{\Theta} \bar{J}\bigl(\xi(\theta),\theta\bigr) \, \diff F(\theta)
 \leq \int_{\Theta} \bar{J}^{\star}(\theta) \, \diff F(\theta)
 \\
 &\leq \int_{\Theta} J(0,\theta) \, \diff F(\theta) + \int_{X} K^{\star}(x) \, \diff x.
\end{aligned}
\end{equation}
The first equality follows from \cref{lem:inv_ass}(i), the first inequality from \eqref{eqn:ironing_bounds}, and the second equality from \eqref{eqn:inv_ass_ironed}. The second inequality holds by definition of $\bar{J}^{\star}$. The third follows from \eqref{eqn:inv_ass_ironed} applied to $\xi^{\star}$, which belongs to $\mathcal{X}$ by \cref{lem:ironed_objective}(ii) and satisfies $\bar{J}\bigl(\xi^{\star}(\theta),\theta\bigr)=\bar{J}^{\star}(\theta)$ for every $\theta\in\Theta$, and from the second inequality in \eqref{eqn:ironing_bounds}. Under condition \eqref{cond:C}, the last term in \eqref{eqn:chain_xi} equals the value of \eqref{eqn:problem} by \eqref{eqn:value_inverse}. Taking an optimal $\xi$ gives equality throughout and proves part~(i).

\subsection{Proof of Part~(ii)}\label{sec:proof_part_ii}

\paragraph{The ironing region} Fix $x\in X$, and let $\Phi$ be as in the proof of \eqref{eqn:ironing_bounds}. By \eqref{eqn:K_quantile} and \eqref{eqn:Kbar_quantile}, $(x,\theta)\in\mathcal{I}$ if and only if $\co[\Phi]\bigl(F(\theta)\bigr)<\Phi\bigl(F(\theta)\bigr)$. Since $\co[\Phi](0)=\Phi(0)$ and $\co[\Phi](1)=\Phi(1)$, the ironing region $\mathcal{I}$ contains no point of the form $(x,\ubar{\theta})$ or $(x,\bar{\theta})$. Moreover, $\bar{K}$ is jointly continuous on $X\times\Theta$, so that $\mathcal{I}$ is open in $X\times\Theta$. First, since $\ir_F\bigl[J_x(x,\,\cdot\,)\bigr]$ is bounded and $F$ is continuous, $\theta\mapsto\bar{K}(x,\theta)$ is continuous. Second, let $x'\in X$, let $\Psi$ be defined as $\Phi$ with $x'$ in place of $x$, and let $\varepsilon\coloneqq\sup_{p\in[0,1]}\bigl\lvert\Psi(p)-\Phi(p)\bigr\rvert$. Then $\co[\Phi]-\varepsilon$ is a convex minorant of $\Psi$, and $\co[\Psi]-\varepsilon$ is a convex minorant of $\Phi$, so that $\bigl\lvert\co[\Psi](p)-\co[\Phi](p)\bigr\rvert\leq\varepsilon$ for every $p\in[0,1]$. By \eqref{eqn:Kbar_quantile}, it follows that
\begin{equation*}
 \sup_{\theta\in\Theta} \, \bigl\lvert\bar{K}(x',\theta)-\bar{K}(x,\theta)\bigr\rvert \leq 2\varepsilon \leq 2\int_{\Theta} \bigl\lvert J_{x}(x',t)-J_{x}(x,t)\bigr\rvert \, \diff F(t),
\end{equation*}
and the right-hand side converges to zero as $x'\to x$ by the bounded convergence theorem.

\paragraph{Allocations that maximize the ironed objective} We record two observations, which we use in the rest of the proof. First, for every $(x,\theta)\in X\times\Theta$,
\begin{equation}\label{eqn:argmax_Kbar}
 \bar{K}(x,\theta) = K^{\star}(x) \implies \vartheta_{\star}(x) \leq \theta \leq \vartheta^{\star}(x).
\end{equation}
To see this, fix $x\in X$ and let $\Phi$ be as in the proof of \eqref{eqn:ironing_bounds}. By \eqref{eqn:K_quantile} and \eqref{eqn:Kbar_quantile}, maximizing $K(x,\,\cdot\,)$ or $\bar{K}(x,\,\cdot\,)$ amounts to minimizing $\Phi$ or $\co[\Phi]$, respectively, over the quantile $p=F(\theta)$. The minimum of $\co[\Phi]$ equals $\min_{p\in[0,1]}\Phi(p)$, because the constant at this value is a convex minorant of $\Phi$. Every minimizer of $\co[\Phi]$ either minimizes $\Phi$ or belongs to an open interval on which $\co[\Phi]$ lies strictly below $\Phi$ and at whose endpoints the two functions coincide. In the latter case, $\co[\Phi]$ is affine on this interval and attains its minimum in its interior, so it is constant there and both endpoints minimize $\Phi$. Hence, every minimizer of $\co[\Phi]$ lies between the smallest and largest minimizers of $\Phi$, which gives \eqref{eqn:argmax_Kbar} since $F$ is strictly increasing.

Second, suppose that condition \eqref{cond:C} holds, and let $\xi\in\mathcal{X}$. By part~(i) of \cref{thm:ironing_IDO}, proved in \cref{sec:proof_part_i}, and by \eqref{eqn:value_inverse} and \eqref{eqn:inv_ass_ironed},
\begin{equation*}
 \int_{X} \Bigl[K^{\star}(x)-\bar{K}\bigl(x,\xi^{-1}(x)\bigr)\Bigr] \, \diff x = \int_{\Theta} \Bigl[\bar{J}^{\star}(\theta)-\bar{J}\bigl(\xi(\theta),\theta\bigr)\Bigr] \, \diff F(\theta).
\end{equation*}
Both integrands are nonnegative, by \eqref{eqn:ironing_bounds} and by definition of $\bar{J}^{\star}$. Hence, $\xi(\theta)\in X^{\star}(\theta)$ for $\diff F$-almost every $\theta\in\Theta$ if and only if, for almost every $x\in X$,
\begin{equation}\label{eqn:Kbar_star}
 \bar{K}\bigl(x,\xi^{-1}(x)\bigr)=K^{\star}(x).
\end{equation}

\paragraph{Characterization of the solutions} For every $\xi\in\mathcal{X}$, consider the condition
\begin{equation}\label{eqn:pooling_loss}
 \int_{X} \Bigl[\bar{K}\bigl(x,\xi^{-1}(x)\bigr)-K\bigl(x,\xi^{-1}(x)\bigr)\Bigr] \, \diff x = 0.
\end{equation}
By \eqref{eqn:chain_xi}, its left-hand side is the difference between the values of $\xi$ under the ironed objective and under the objective.

\begin{lemma}\label{lem:characterization}
 Suppose that condition \eqref{cond:C} holds. An allocation $\xi\in\mathcal{X}$ solves \eqref{eqn:problem} if and only if $\xi(\theta)\in X^{\star}(\theta)$ for $\diff F$-almost every $\theta\in\Theta$ and $\xi$ satisfies \eqref{eqn:pooling_loss}.
\end{lemma}
\begin{proof}[Proof of \cref{lem:characterization}]
 By Lemmas~\ref{lem:inv_ass} and~\ref{lem:sol_aux}(ii), $\xi$ solves \eqref{eqn:problem} if and only if $\xi^{-1}(x)\in\Theta^{\star}(x)$, that is, $K\bigl(x,\xi^{-1}(x)\bigr)=K^{\star}(x)$, for almost every $x\in X$. By \eqref{eqn:ironing_bounds}, this equality holds if and only if $\bar{K}\bigl(x,\xi^{-1}(x)\bigr)=K^{\star}(x)$ and $K\bigl(x,\xi^{-1}(x)\bigr)=\bar{K}\bigl(x,\xi^{-1}(x)\bigr)$. By the second observation above, the first of these equalities holds for almost every $x\in X$ if and only if $\xi(\theta)\in X^{\star}(\theta)$ for $\diff F$-almost every $\theta\in\Theta$. Since $K\leq\bar{K}$ by \eqref{eqn:ironing_bounds}, the second holds for almost every $x\in X$ if and only if $\xi$ satisfies \eqref{eqn:pooling_loss}.
\end{proof}

The next lemma characterizes the allocations that satisfy \eqref{eqn:pooling_loss}, whether or not condition \eqref{cond:C} holds. For every $\theta\in(\ubar{\theta},\bar{\theta})$, let $\xi(\theta^{-})$ and $\xi(\theta^{+})$ denote the left and right limits of $\xi$ at $\theta$. We say that \emph{no jump of $\xi$ crosses $\mathcal{I}$} if, for every $\theta\in(\ubar{\theta},\bar{\theta})$ at which $\xi$ is discontinuous and every $x\in\bigl[\xi(\theta^{-}),\xi(\theta^{+})\bigr]$, we have $(x,\theta)\notin\mathcal{I}$.

\begin{lemma}\label{lem:pooling}
 For every $\xi\in\mathcal{X}$, the following three statements are equivalent:
 \begin{enumerate}[(i)]
 \item $\xi$ satisfies \eqref{eqn:pooling_loss}.
 \item $\bigl(x,\xi^{-1}(x)\bigr)\notin\mathcal{I}$ for every $x\in X$.
 \item $\xi$ has the pooling property, and no jump of $\xi$ crosses $\mathcal{I}$.
 \end{enumerate}
\end{lemma}

Statement~(ii) is equivalent to the generalized pooling property of \citet[footnote~12]{Toikka2011}.\footnote{In the notation of this paper, the property of \citet[footnote~12]{Toikka2011} requires that $\xi$ be constant on every open interval $U\subseteq\Theta$ for which there exists $x\in X$ such that $\xi^{-1}(x)\in U$ and $(x,\theta)\in\mathcal{I}$ for every $\theta\in U$. Since $\xi(\theta)<x$ for every $\theta<\xi^{-1}(x)$ and $\xi(\theta)\geq x$ for every $\theta>\xi^{-1}(x)$, the allocation $\xi$ is not constant on any such interval. Hence, $\xi$ has this property if and only if no such interval exists, that is, if and only if $\bigl(x,\xi^{-1}(x)\bigr)\notin\mathcal{I}$ for every $x\in X$.} By \eqref{eqn:chain_xi} and \cref{lem:pooling}, the value of an allocation that does not have the pooling property is strictly lower under the objective than under the ironed objective. To use statement~(iii) of \cref{lem:pooling}, we must also understand when a jump of the allocation can cross the ironing region. The next lemma addresses this question for allocations that maximize the ironed objective at $\diff F$-almost every type.

\begin{lemma}\label{lem:pooling_jump}
 Suppose that condition \eqref{cond:C} holds. Let $\xi\in\mathcal{X}$ be such that $\xi(\theta)\in X^{\star}(\theta)$ for $\diff F$-almost every $\theta\in\Theta$, and let $\theta_{0}\in(\ubar{\theta},\bar{\theta})$ be a type at which $\xi$ is discontinuous. Then either $(x,\theta_{0})\in\mathcal{I}$ for every $x\in\bigl[\xi(\theta_{0}^{-}),\xi(\theta_{0}^{+})\bigr]$, or $(x,\theta_{0})\notin\mathcal{I}$ for every $x\in\bigl[\xi(\theta_{0}^{-}),\xi(\theta_{0}^{+})\bigr]$.
\end{lemma}

The proofs of \cref{lem:pooling,lem:pooling_jump} are in Appendix~\ref{app:proof_pooling}. By \cref{lem:characterization,lem:pooling}, it remains to show that no jump of $\xi$ crosses $\mathcal{I}$ if $\xi$ has the pooling property and $\xi(\theta)\in X^{\star}(\theta)$ for $\diff F$-almost every $\theta\in\Theta$. Suppose instead that a jump of such an allocation crosses $\mathcal{I}$ at some $(x,\theta_{0})$. By \cref{lem:pooling_jump}, the points $\bigl(\xi(\theta_{0}^{-}),\theta_{0}\bigr)$, $\bigl(\xi(\theta_{0}),\theta_{0}\bigr)$, and $\bigl(\xi(\theta_{0}^{+}),\theta_{0}\bigr)$ belong to $\mathcal{I}$. Since $\mathcal{I}$ is open, and $\xi(\theta)$ converges to $\xi(\theta_{0}^{-})$ as $\theta\to\theta_{0}^{-}$ and to $\xi(\theta_{0}^{+})$ as $\theta\to\theta_{0}^{+}$, there exists an open interval $U\subseteq\Theta$ that contains $\theta_{0}$ such that $\bigl(\xi(\theta),\theta\bigr)\in\mathcal{I}$ for every $\theta\in U$. Since $\xi$ is not constant on $U$, this contradicts the pooling property.

\paragraph{The extremal selections} By \cref{lem:ironed_objective}(ii), $\xi_{\star}$ and $\xi^{\star}$ belong to $\mathcal{X}$. Once we establish their optimality under condition \eqref{cond:C}, the pooling property follows from \cref{lem:characterization,lem:pooling}. To compare their inverse allocations with the solutions of \eqref{eqn:aux_problem}, we use the fact that taking generalized inverses reverses the order. For every $\xi,\chi\in\mathcal{X}$ such that $\xi(\theta)\leq\chi(\theta)$ for $\diff F$-almost every $\theta\in\Theta$, and for every $x\in X$,
\begin{equation}\label{eqn:inverse_order}
 \chi^{-1}(x)\leq\xi^{-1}(x).
\end{equation}
Indeed, for every $x\in X$, the set of types that receive at least $x$ under $\xi$ has mass $1-F\bigl(\xi^{-1}(x)\bigr)$, because $F$ is continuous. Under $\chi$, this mass is at least as large. Since $F$ is strictly increasing, \eqref{eqn:inverse_order} follows.

Suppose that condition \eqref{cond:C} holds. We now show that $\xi_{\star}^{-1}(x)=\vartheta^{\star}(x)$ for almost every $x\in X$. On the one hand, $\xi_{\star}(\theta)\in X^{\star}(\theta)$ for every $\theta\in\Theta$. Hence, for almost every $x\in X$, \eqref{eqn:Kbar_star} gives $\bar{K}\bigl(x,\xi_{\star}^{-1}(x)\bigr)=K^{\star}(x)$, and \eqref{eqn:argmax_Kbar} gives $\xi_{\star}^{-1}(x)\leq\vartheta^{\star}(x)$. On the other hand, $\vartheta^{\star}\in\mathcal{T}$ by \cref{lem:sol_aux}(ii), so that, by \cref{lem:inv_ass}(ii), there exists $\chi\in\mathcal{X}$ such that $\chi^{-1}(x)=\vartheta^{\star}(x)$ for all but countably many $x\in X$. Since $\chi^{-1}(x)\in\Theta^{\star}(x)$ for almost every $x\in X$, $\chi^{-1}$ solves \eqref{eqn:aux_problem} by \cref{lem:sol_aux}(ii), so that $\chi$ solves \eqref{eqn:problem}. By \cref{lem:characterization}, $\chi(\theta)\in X^{\star}(\theta)$, and thus $\xi_{\star}(\theta)\leq\chi(\theta)$, for $\diff F$-almost every $\theta\in\Theta$. By \eqref{eqn:inverse_order}, $\xi_{\star}^{-1}(x)\geq\chi^{-1}(x)=\vartheta^{\star}(x)$ for all but countably many $x\in X$.

The same argument, with $\vartheta_{\star}$ in place of $\vartheta^{\star}$ and the inequalities reversed, shows that $(\xi^{\star})^{-1}(x)=\vartheta_{\star}(x)$ for almost every $x\in X$. Hence, $\xi_{\star}^{-1}(x)$ and $(\xi^{\star})^{-1}(x)$ belong to $\Theta^{\star}(x)$ for almost every $x\in X$, so that $\xi_{\star}^{-1}$ and $(\xi^{\star})^{-1}$ solve \eqref{eqn:aux_problem} by \cref{lem:sol_aux}(ii). Therefore, $\xi_{\star}$ and $\xi^{\star}$ solve \eqref{eqn:problem}.\qed

\begin{remark}\label{rem:not_necessary}
The proof of \cref{thm:ironing_IDO} uses condition \eqref{cond:C} only through \cref{lem:sso}. For part~(i), it suffices that some nondecreasing function select a maximizer of $K(x,\,\cdot\,)$ at almost every $x\in X$, whereas part~(ii) uses the strong set order itself, in the proof of \cref{lem:pooling_jump}. By Theorem~1 in \citet{QuahStrulovici2009}, condition \eqref{cond:C} holds if and only if the conclusion of \cref{lem:sso} holds for the sets of maximizers of $K(x,\,\cdot\,)$ over every interval of types, which is more than the proof requires.
\end{remark}

\section{Concluding Remarks}\label{sec:conclusion}

This paper shows that the ironing technique of \citet{Myerson1981} and \citet{Toikka2011} solves the problem of maximizing an expected objective over nondecreasing allocations under a condition that is weaker than the concavity of the objective. The condition requires the cutoff types that maximize the aggregate marginal objective to rise with the allocation level in every interval of types. Under this condition, maximizing the ironed objective type by type yields the value of the problem, and an allocation is a solution if and only if it maximizes the ironed objective at almost every type and has the pooling property. In the quasi-linear principal-agent model, each of the four standard curvature conditions that have been used to solve the problem when the monotonicity constraint binds implies this condition, so that ironing characterizes the optimal mechanisms under all of them. A weak form of the condition of \citet{Jullien2000} is necessary and sufficient for this condition to hold for every type distribution and every choice of welfare weights.

Several applications involve constraints beyond monotonicity. The allocation may have to lie between two nondecreasing functions, in which case the feasible set is a \emph{monotone function interval} \citep{YangZentefis2024}. It may also have to satisfy \emph{majorization constraints} \citep{KleinerMoldovanuStrack2021}. \citet[Online Appendix~B.1]{CorraoFlynnSastry2023} solve a nonlinear pricing problem with a concave objective under a pointwise upper bound on the allocation, using the inverse allocation approach of \citet{NoldekeSamuelson2007}. For certain monotone function intervals, the ironing technique extends to concave objectives \citep{Barros2026,ValenzuelaStookeyPoggi2026} and to a class of separable objectives \citep{ValenzuelaStookeyPoggi2026}. \citet{KangWatt2026} solve two problems with strictly concave objectives, one under a pointwise lower bound on the allocation and the other under majorization constraints, by combining a Lagrangian approach with ironing. Extending the ironing technique to these constraints under condition \eqref{cond:C} is an interesting avenue for future research.

\begin{appendices}

\section{Omitted Proofs for \texorpdfstring{\cref{thm:ironing_IDO}}{Theorem 1}}\label{app:theorem}

\subsection{Proof of \texorpdfstring{\cref{lem:inv_ass}}{Lemma 2}}\label{app:proof_inv_ass}

\begin{proof}
 We first prove claim~(i). Let $\xi\in \mathcal{X}$. Since $x\mapsto J(x,\theta)$ is continuously differentiable, for every $\theta\in\Theta$, we have
 \begin{equation*}
 J\bigl(\xi(\theta),\theta\bigr) - J(0,\theta) = \int_{0}^{\xi(\theta)} J_{x}(x,\theta) \, \diff x = \int_{X} \Ind\bigl\{\xi(\theta)\geq x\bigr\} J_{x}(x,\theta) \, \diff x.
 \end{equation*}
 Hence,
 \begin{equation}\label{eqn:integral_fubini}
 \int_{\Theta} \Bigl[ J\bigl(\xi(\theta),\theta\bigr) - J(0,\theta) \Bigr] \, \diff F(\theta) = \int_{\Theta} \int_{X} \Ind\bigl\{\xi(\theta)\geq x\bigr\} J_{x}(x,\theta) \, \diff x \, \diff F(\theta).
 \end{equation}
 The function $J_{x}$ is bounded and jointly measurable (see \cref{sec:problem}). Since $\xi$ is nondecreasing, it is Borel measurable, and so is the function $(x,\theta)\mapsto \Ind\bigl\{\xi(\theta)\geq x\bigr\}$. Hence, the integrand on the right-hand side of \eqref{eqn:integral_fubini} is bounded and measurable, and thus integrable on $X\times \Theta$. By Fubini's theorem,
 \begin{equation}\label{eqn:after_fubini}
 \int_{\Theta} \Bigl[ J\bigl(\xi(\theta),\theta\bigr) - J(0,\theta) \Bigr] \, \diff F(\theta) = \int_{X} \int_{\Theta} \Ind\bigl\{\xi(\theta)\geq x\bigr\} J_{x}(x,\theta) \, \diff F(\theta) \, \diff x.
 \end{equation}

 Fix $x\in X$. Since $\xi$ is nondecreasing, if a type receives at least $x$, then so does every higher type. Hence, the set of types $\theta$ such that $\xi(\theta)\geq x$ is either empty, in which case $\xi^{-1}(x)=\bar{\theta}$, or an interval with endpoints $\xi^{-1}(x)$ and $\bar{\theta}$, which contains $\bar{\theta}$ and may or may not contain $\xi^{-1}(x)$. Since $F$ is continuous, in both cases we have
 \begin{equation*}
 \int_{\Theta} \Ind\bigl\{\xi(\theta)\geq x\bigr\} J_{x}(x,\theta) \, \diff F(\theta) = \int_{\xi^{-1}(x)}^{\bar{\theta}} J_{x}(x,\theta) \, \diff F(\theta) = K\bigl(x,\xi^{-1}(x)\bigr).
 \end{equation*}
 Substituting this expression into \eqref{eqn:after_fubini} yields the desired result.

 We now prove claim~(ii). Let $\vartheta\in\mathcal{T}$, and define $\xi\colon\Theta\to X$, for every $\theta\in\Theta$, by
 \begin{equation*}
 \xi(\theta) \coloneqq \sup\bigl\{x\in X \bigm\vert \vartheta(x)<\theta\bigr\},
 \end{equation*}
 with the convention $\sup\varnothing = 0$. The function $\xi$ is nondecreasing, so that $\xi\in\mathcal{X}$. Fix $x\in(0,\bar{x}]$, and let $\theta\in\Theta$. If $\theta>\vartheta(x)$, then $\xi(\theta)\geq x$ by definition of $\xi$. If $\xi(\theta)\geq x$, then, for every $y\in[0,x)$, there exists $x'>y$ such that $\vartheta(x')<\theta$, so that $\vartheta(y)<\theta$ because $\vartheta$ is nondecreasing, and thus $\theta\geq\sup_{y\in[0,x)}\vartheta(y)$. By definition of $\xi^{-1}$, with the convention $\inf\varnothing=\bar{\theta}$, it follows that
 \begin{equation}\label{eqn:sandwich}
 \sup_{y\in[0,x)}\vartheta(y) \leq \xi^{-1}(x) \leq \vartheta(x).
 \end{equation}

 Finally, since $\vartheta$ is nondecreasing, it has at most countably many discontinuities, and $\sup_{y\in[0,x)}\vartheta(y)=\vartheta(x)$ at every $x\in(0,\bar{x}]$ at which $\vartheta$ is continuous. By \eqref{eqn:sandwich}, $\xi^{-1}(x)=\vartheta(x)$ for all but countably many $x\in X$.
\end{proof}

\subsection{Proof of \texorpdfstring{\cref{lem:ironed_objective}}{Lemma 4}}\label{app:proof_ironed_objective}

\begin{proof}
 We first prove claim~(i). Boundedness holds because, for every $x\in X$, $\ir_F\bigl[J_x(x,\,\cdot\,)\bigr]$ is bounded by $\sup_{(y,t)\in X\times\Theta}\lvert J_x(y,t)\rvert$. To prove measurability, for every $(x,p)\in X\times[0,1]$, let
 \begin{equation*}
 \Phi(x,p) \coloneqq \int_0^p J_x\bigl(x,F^{-1}(q)\bigr) \, \diff q.
 \end{equation*}
 That is, for every fixed $x\in X$, $\Phi(x,\,\cdot\,)$ is the function $\Phi$ defined in \cref{sec:ironing_operator} for $\varphi=J_x(x,\,\cdot\,)$ and $W=F$. As shown in \cref{sec:proof_part_ii}, for every $x,x'\in X$ and $p\in[0,1]$, we have $\bigl\lvert\co\bigl[\Phi(x',\,\cdot\,)\bigr](p)-\co\bigl[\Phi(x,\,\cdot\,)\bigr](p)\bigr\rvert\leq\int_{\Theta}\bigl\lvert J_x(x',t)-J_x(x,t)\bigr\rvert\,\diff F(t)$, which converges to zero as $x'\to x$. Hence, for every $p\in[0,1]$, the function $x\mapsto\co\bigl[\Phi(x,\,\cdot\,)\bigr](p)$ is continuous on $X$.

 Next, for every integer $n\geq 1$ and every $(x,\theta)\in X\times\Theta$, let
 \begin{equation*}
 \Delta_n(x,\theta) \coloneqq n\Bigl[\co\bigl[\Phi(x,\,\cdot\,)\bigr]\bigl(\min\bigl\{F(\theta)+\tfrac{1}{n},1\bigr\}\bigr)-\co\bigl[\Phi(x,\,\cdot\,)\bigr]\bigl(F(\theta)\bigr)\Bigr].
 \end{equation*}
 For every $(x,\theta)\in X\times[\ubar{\theta},\bar{\theta})$, we have $F(\theta)<1$, so that $\Delta_n(x,\theta)$ converges to the right-hand derivative of the convex function $\co\bigl[\Phi(x,\,\cdot\,)\bigr]$ at $F(\theta)$, that is, to $\ir_F\bigl[J_x(x,\,\cdot\,)\bigr](\theta)$, as $n\to\infty$. Each $\Delta_n$ is continuous in $x$, and measurable in $\theta$ because $\co\bigl[\Phi(x,\,\cdot\,)\bigr]$ is convex and $F$ is continuous. Hence, each $\Delta_n$ is jointly measurable \citep[Lemma~4.51]{AliprantisBorder2006}, and so is the function $(x,\theta)\mapsto\ir_F\bigl[J_x(x,\,\cdot\,)\bigr](\theta)$ on $X\times[\ubar{\theta},\bar{\theta})$, as a pointwise limit of jointly measurable functions. Finally, since $\ir_F\bigl[J_x(x,\,\cdot\,)\bigr](\bar{\theta})$ is the limit of $\ir_F\bigl[J_x(x,\,\cdot\,)\bigr](\theta)$ as $\theta\to\bar{\theta}^{-}$, the function $x\mapsto\ir_F\bigl[J_x(x,\,\cdot\,)\bigr](\bar{\theta})$ is measurable as well, and joint measurability on $X\times\Theta$ follows.

 We now prove claim~(ii). Let $x,x'\in X$ and $\theta,\theta'\in\Theta$ be such that $x<x'$ and $\theta<\theta'$. Since $\ir_F\bigl[J_x(y,\,\cdot\,)\bigr]$ is nondecreasing for every $y\in X$, the definition of $\bar{J}$ yields
 \begin{align*}
 \bar{J}(x',\theta')-\bar{J}(x,\theta') &= \int_{x}^{x'} \ir_F\bigl[J_x(y,\,\cdot\,)\bigr](\theta') \, \diff y
 \\
 &\geq \int_{x}^{x'} \ir_F\bigl[J_x(y,\,\cdot\,)\bigr](\theta) \, \diff y = \bar{J}(x',\theta)-\bar{J}(x,\theta).
 \end{align*}
 Hence, $\bar{J}$ has increasing differences, and $\xi_\star$ and $\xi^\star$ are nondecreasing by Theorem~6.2 in \citet{Topkis1978}.
\end{proof}

\subsection{Proof of \texorpdfstring{\cref{lem:pooling,lem:pooling_jump}}{Lemmas 6 and 7}}\label{app:proof_pooling}

\begin{proof}[Proof of \cref{lem:pooling}]
 We first show that statements~(i) and (ii) are equivalent. The integrand in \eqref{eqn:pooling_loss} is nonnegative by \eqref{eqn:ironing_bounds}. The inverse allocation $\xi^{-1}$ is left-continuous on $(0,\bar{x}]$. Indeed, let $x\in(0,\bar{x}]$, let $(x_{n})_{n\geq 1}$ be an increasing sequence that converges to $x$, and suppose that $\lim_{n\to\infty}\xi^{-1}(x_{n})<\theta<\xi^{-1}(x)$ for some $\theta\in\Theta$. Then $\xi(\theta)<x$, whereas $\xi(\theta)\geq x_{n}$ for every $n\geq 1$, which is impossible because $(x_{n})_{n\geq 1}$ converges to $x$. Since $K$ and $\bar{K}$ are continuous, this integrand is left-continuous on $(0,\bar{x}]$, so that it vanishes almost everywhere on $X$ if and only if it vanishes everywhere on $(0,\bar{x}]$. Moreover, it vanishes at $0$ because $\xi^{-1}(0)=\ubar{\theta}$.

 We next show that statement~(ii) implies statement~(iii). Let $\theta\in(\ubar{\theta},\bar{\theta})$ be a type at which $\xi$ is discontinuous. For every $x$ such that $\xi(\theta^{-})<x<\xi(\theta^{+})$, we have $\xi(t)<x$ for every $t<\theta$ and $\xi(t)>x$ for every $t>\theta$, so that $\xi^{-1}(x)=\theta$, and thus $(x,\theta)\notin\mathcal{I}$ by (ii). Since the complement of $\mathcal{I}$ is closed, $(x,\theta)\notin\mathcal{I}$ for every $x\in\bigl[\xi(\theta^{-}),\xi(\theta^{+})\bigr]$. Hence, no jump of $\xi$ crosses $\mathcal{I}$. Now let $U\subseteq\Theta$ be an interval such that $\bigl(\xi(t),t\bigr)\in\mathcal{I}$ for every $t\in U$, and suppose, toward a contradiction, that $\xi(a)<\xi(b)$ for some $a,b\in U$. Let $\theta\coloneqq\xi^{-1}\bigl(\xi(b)\bigr)$. Since $\xi(t)<\xi(b)$ for every $t\leq a$, we have $a\leq\theta\leq b$, so that $\theta\in U$. If $\xi(\theta)=\xi(b)$, then $\bigl(\xi(\theta),\theta\bigr)\notin\mathcal{I}$ by (ii), which contradicts the fact that $\theta\in U$. Otherwise, $\xi(\theta)<\xi(b)\leq\xi(t)$ for every $t>\theta$, so that $\xi^{-1}(y)=\theta$, and thus $(y,\theta)\notin\mathcal{I}$ by (ii), for every $y\in\bigl(\xi(\theta),\xi(b)\bigr]$. Since the complement of $\mathcal{I}$ is closed, $\bigl(\xi(\theta),\theta\bigr)\notin\mathcal{I}$, which again contradicts the fact that $\theta\in U$. Hence, $\xi$ is constant on $U$.

 Finally, we show that statement~(iii) implies statement~(ii). Let $x\in X$ and $\theta\coloneqq\xi^{-1}(x)$, and suppose, toward a contradiction, that $(x,\theta)\in\mathcal{I}$, so that $\theta\in(\ubar{\theta},\bar{\theta})$. Since $\xi(t)<x$ for every $t<\theta$ and $\xi(t)\geq x$ for every $t>\theta$, we have $\xi(\theta^{-})\leq x\leq\xi(\theta^{+})$. If $\xi$ is discontinuous at $\theta$, this contradicts the second part of (iii). Otherwise, $\xi$ is continuous at $\theta$, so that $\xi(\theta)=x$. Since $\mathcal{I}$ is open, there exists an open interval $U\subseteq\Theta$ that contains $\theta$ such that $\bigl(\xi(t),t\bigr)\in\mathcal{I}$ for every $t\in U$. By the pooling property, $\xi$ is constant on $U$, which contradicts the fact that $\xi(t)<x$ for every $t<\theta$.
\end{proof}

\begin{proof}[Proof of \cref{lem:pooling_jump}]
 For every $x$ such that $\xi(\theta_{0}^{-})<x<\xi(\theta_{0}^{+})$, we have $\xi(\theta)<x$ for every $\theta<\theta_{0}$ and $\xi(\theta)>x$ for every $\theta>\theta_{0}$, so that $\xi^{-1}(x)=\theta_{0}$. Hence, by \eqref{eqn:Kbar_star}, $\bar{K}(x,\theta_{0})=K^{\star}(x)$ for almost every such $x$, and thus for every $x\in\bigl[\xi(\theta_{0}^{-}),\xi(\theta_{0}^{+})\bigr]$, because $\bar{K}$ and $K^{\star}$ are continuous.

 For every $x$ in this interval, we have $\vartheta_{\star}(x)\leq\theta_{0}\leq\vartheta^{\star}(x)$ by \eqref{eqn:argmax_Kbar}, and $(x,\theta_{0})\in\mathcal{I}$ if and only if $K(x,\theta_{0})<K^{\star}(x)$, that is, if and only if $\theta_{0}\notin\Theta^{\star}(x)$. Let $x$ and $y$ be two points of this interval such that $x<y$. By \cref{lem:sso}, $\Theta^{\star}(y)$ dominates $\Theta^{\star}(x)$ in the strong set order. If $\theta_{0}\in\Theta^{\star}(y)$, then $\min\bigl\{\vartheta^{\star}(x),\theta_{0}\bigr\}=\theta_{0}$ belongs to $\Theta^{\star}(x)$. If $\theta_{0}\in\Theta^{\star}(x)$, then $\max\bigl\{\theta_{0},\vartheta_{\star}(y)\bigr\}=\theta_{0}$ belongs to $\Theta^{\star}(y)$. Hence, either $\theta_{0}\in\Theta^{\star}(x)$ for every $x$ in this interval, or $\theta_{0}\notin\Theta^{\star}(x)$ for every $x$ in this interval.
\end{proof}

\section{Proofs of Additional Results}\label{app:additional}

\subsection{Proof of \texorpdfstring{\cref{prop:sufficient}}{Proposition 1}}\label{app:proof_sufficient}

\begin{proof}
 Let $x,x'\in X$ be such that $x<x'$. For every $\theta\in\Theta$, let $\alpha(\theta)\coloneqq a(x',\theta)/a(x,\theta)$. The function $\alpha$ is positive, and it is nondecreasing because $a$ is log-supermodular. Moreover, $J_{x}(x',\theta)\leq\alpha(\theta)J_{x}(x,\theta)$ for every $\theta\in\Theta$, because $y\mapsto J_{x}(y,\theta)/a(y,\theta)$ is nonincreasing. By the change of variable $q=F(t)$, for every $y\in X$ and $p\in[0,1]$, we have $K\bigl(y,F^{-1}(p)\bigr)=\int_{p}^{1}J_{x}\bigl(y,F^{-1}(q)\bigr)\,\diff q$. Hence, the function $p\mapsto K\bigl(y,F^{-1}(p)\bigr)$ is absolutely continuous on $[0,1]$, and its derivative at almost every $p\in[0,1]$ is $-J_{x}\bigl(y,F^{-1}(p)\bigr)$. By Proposition~2 in \citet{QuahStrulovici2009}, applied with the function $\alpha\circ F^{-1}$, it follows that $p\mapsto K\bigl(x',F^{-1}(p)\bigr)$ dominates $p\mapsto K\bigl(x,F^{-1}(p)\bigr)$ by the IDO\@. Since $F^{-1}$ is strictly increasing, $K(x',\,\cdot\,)$ dominates $K(x,\,\cdot\,)$ by the IDO as well. Hence, $\bigl\{K(x,\,\cdot\,)\bigr\}_{x\in X}$ is an IDO family.
\end{proof}

\subsection{Proof of \texorpdfstring{\cref{prop:quasi_concavity}}{Proposition 2}}\label{app:proof_quasi_concavity}

\begin{proof}
 Let $\theta_{0}\in\Theta$ be such that $x\mapsto J(x,\theta_{0})$ is not quasi-concave. Then there exist $y_{1},y_{2},y_{3}\in X$ such that $y_{1}<y_{2}<y_{3}$ and $J(y_{2},\theta_{0})<\min\bigl\{J(y_{1},\theta_{0}),J(y_{3},\theta_{0})\bigr\}$. By the mean value theorem, there exist $x\in(y_{1},y_{2})$ and $x'\in(y_{2},y_{3})$ such that
 \begin{equation}\label{eqn:not_qc}
 J_{x}(x,\theta_{0})<0<J_{x}(x',\theta_{0}).
 \end{equation}
 We show that \eqref{eqn:not_qc} contradicts condition \eqref{cond:C} in each of the two cases of \cref{prop:quasi_concavity}.

 Suppose first that $\theta_{0}$ is a continuity type. Then there exist $\theta,\theta'\in\Theta$ such that $\theta<\theta'$, $\theta\leq\theta_{0}\leq\theta'$, and $J_{x}(x,t)<0<J_{x}(x',t)$ for every $t\in[\theta,\theta']$. Since $F$ is strictly increasing, it follows that $t\mapsto K(x,t)$ is strictly increasing and $t\mapsto K(x',t)$ is strictly decreasing on $[\theta,\theta']$. Hence, $K(x,\theta')\geq K(x,t)$ for every $t\in[\theta,\theta']$, but $K(x',\theta')<K(x',\theta)$, which contradicts condition \eqref{cond:C}.

 We now construct a set of types of $\diff F$-measure zero, which does not depend on $\theta_{0}$, $x$, or $x'$, and show that \eqref{eqn:not_qc} contradicts condition \eqref{cond:C} whenever $\theta_{0}$ lies outside this set. For every $y\in X$, let $\Phi(y,\,\cdot\,)$ be the function defined in Appendix~\ref{app:proof_ironed_objective}, so that $K(y,\theta)=\Phi(y,1)-\Phi\bigl(y,F(\theta)\bigr)$ for every $(y,\theta)\in X\times\Theta$ by \eqref{eqn:K_quantile}. Let $D$ be a countable dense subset of $X$. By the Lebesgue differentiation theorem, there exists a set $N\subseteq[0,1]$ of Lebesgue measure zero, which contains $0$ and $1$, such that, for every $y\in D$ and $p\in[0,1]\setminus N$, the function $\Phi(y,\,\cdot\,)$ is differentiable at $p$, with derivative $J_{x}\bigl(y,F^{-1}(p)\bigr)$. The set of types $\theta$ such that $F(\theta)\in N$ has $\diff F$-measure zero. Suppose that $\theta_{0}$ does not belong to this set. Since $y\mapsto J_{x}(y,\theta_{0})$ is continuous and $D$ is dense in $X$, we can assume that $x$ and $x'$ in \eqref{eqn:not_qc} belong to $D$. Then the derivatives of $\Phi(x,\,\cdot\,)$ and $\Phi(x',\,\cdot\,)$ at $F(\theta_{0})$ are negative and positive, respectively. Hence, $\Phi(x,p)>\Phi\bigl(x,F(\theta_{0})\bigr)$ and $\Phi(x',p)<\Phi\bigl(x',F(\theta_{0})\bigr)$ for every $p<F(\theta_{0})$ close enough to $F(\theta_{0})$. Since $F$ is continuous and strictly increasing, there exists $\theta\in\Theta$ such that $\theta<\theta_{0}$ and these inequalities hold at $p=F(t)$ for every $t\in[\theta,\theta_{0})$. Then $K(x,\theta_{0})\geq K(x,t)$ for every $t\in[\theta,\theta_{0}]$, but $K(x',\theta_{0})<K(x',\theta)$, which contradicts condition \eqref{cond:C}.
\end{proof}

\subsection{Proof of \texorpdfstring{\cref{prop:pseudo_concavity}}{Proposition 3}}\label{app:proof_pseudo_concavity}

\begin{proof}
 Suppose that condition \eqref{cond:C} holds. For every $x\in X$, let $\Phi(x,\,\cdot\,)$ be the function defined in Appendix~\ref{app:proof_ironed_objective}. As shown in \cref{sec:proof_part_ii}, for every $x\in X$, the smallest and the largest minimizers of $\Phi(x,\,\cdot\,)$ are $F\bigl(\vartheta_{\star}(x)\bigr)$ and $F\bigl(\vartheta^{\star}(x)\bigr)$, and every $q\in[0,1]$ at which $\co\bigl[\Phi(x,\,\cdot\,)\bigr]$ is equal to the minimum value of $\Phi(x,\,\cdot\,)$ lies between them. Conversely, since $\co\bigl[\Phi(x,\,\cdot\,)\bigr]\leq\Phi(x,\,\cdot\,)$ on $[0,1]$ and $\co\bigl[\Phi(x,\,\cdot\,)\bigr]$ is bounded below by the minimum value of $\Phi(x,\,\cdot\,)$, the convex function $\co\bigl[\Phi(x,\,\cdot\,)\bigr]$ is equal to this value at $F\bigl(\vartheta_{\star}(x)\bigr)$ and at $F\bigl(\vartheta^{\star}(x)\bigr)$, and thus at every point between them. Hence, for every $x\in X$, the set of minimizers of $\co\bigl[\Phi(x,\,\cdot\,)\bigr]$ is the interval with endpoints $F\bigl(\vartheta_{\star}(x)\bigr)$ and $F\bigl(\vartheta^{\star}(x)\bigr)$.

 We first show that $x\mapsto \bar{J}(x,\theta)$ is quasi-concave for every $\theta\in\Theta$. Fix $\theta\in[\ubar{\theta},\bar{\theta})$, and let $x\in X$. By definition, $\ir_F\bigl[J_x(x,\,\cdot\,)\bigr](\theta)$ is the right-hand derivative of the convex function $\co\bigl[\Phi(x,\,\cdot\,)\bigr]$ at $F(\theta)$. Since $F\bigl(\vartheta^{\star}(x)\bigr)$ is the largest minimizer of this function and $F$ is strictly increasing, this derivative is nonnegative if $\theta\geq\vartheta^{\star}(x)$, and nonpositive if $\theta<\vartheta^{\star}(x)$. Since $\vartheta^{\star}$ is nondecreasing by \cref{lem:sol_aux}(ii), there exists $x_{0}\in X$ such that $\vartheta^{\star}(x)\leq\theta$ for every $x<x_{0}$ and $\vartheta^{\star}(x)>\theta$ for every $x>x_{0}$. By definition of $\bar{J}$, the function $x\mapsto \bar{J}(x,\theta)$ is thus nondecreasing on $[0,x_{0}]$ and nonincreasing on $[x_{0},\bar{x}]$, so that it is quasi-concave. Finally, by definition of the ironing operator and the bounded convergence theorem, $\bar{J}(x,\theta)-J(0,\theta)$ converges to $\bar{J}(x,\bar{\theta})-J(0,\bar{\theta})$ as $\theta\to\bar{\theta}^{-}$ for every $x\in X$. Since a pointwise limit of quasi-concave functions is quasi-concave, so is $x\mapsto \bar{J}(x,\bar{\theta})$.

 For the rest of the proof, fix a continuity type $\theta\in(\ubar{\theta},\bar{\theta})$, so that $F(\theta)\in(0,1)$.

 We show that $x\mapsto \bar{J}(x,\theta)$ is continuously differentiable, following the proof of Lemma~4.9 in \citet{Toikka2011}. Let $x\in X$. Since $J_x(x,\,\cdot\,)$ is continuous at $\theta$ and $F^{-1}$ is continuous, $\Phi(x,\,\cdot\,)$ is differentiable at $F(\theta)$. Hence, so is $\co\bigl[\Phi(x,\,\cdot\,)\bigr]$. Indeed, either $\co\bigl[\Phi(x,\,\cdot\,)\bigr]\bigl(F(\theta)\bigr)<\Phi\bigl(x,F(\theta)\bigr)$, in which case $\co\bigl[\Phi(x,\,\cdot\,)\bigr]$ is affine in a neighborhood of $F(\theta)$, or $\co\bigl[\Phi(x,\,\cdot\,)\bigr]\bigl(F(\theta)\bigr)=\Phi\bigl(x,F(\theta)\bigr)$, in which case every line that supports $\co\bigl[\Phi(x,\,\cdot\,)\bigr]$ at $F(\theta)$ lies below $\Phi(x,\,\cdot\,)$ and touches it at $F(\theta)$, so that its slope is the derivative of $\Phi(x,\,\cdot\,)$ at $F(\theta)$. Therefore, $\ir_F\bigl[J_x(x,\,\cdot\,)\bigr](\theta)$ is the derivative of $\co\bigl[\Phi(x,\,\cdot\,)\bigr]$ at $F(\theta)$. Let $(x_n)_{n\geq 1}$ be a sequence in $X$ that converges to $x$. Since $\co\bigl[\Phi(x_n,\,\cdot\,)\bigr]$ is convex, for every $n\geq 1$ and every $h>0$ such that $F(\theta)-h\geq 0$ and $F(\theta)+h\leq 1$, its right-hand derivative at $F(\theta)$, which is $\ir_F\bigl[J_x(x_n,\,\cdot\,)\bigr](\theta)$, lies between its difference quotients over $\bigl[F(\theta)-h,F(\theta)\bigr]$ and over $\bigl[F(\theta),F(\theta)+h\bigr]$. As shown in Appendix~\ref{app:proof_ironed_objective}, $\co\bigl[\Phi(x_n,\,\cdot\,)\bigr](q)$ converges to $\co\bigl[\Phi(x,\,\cdot\,)\bigr](q)$ for every $q\in[0,1]$ as $n\to\infty$. Letting $n\to\infty$ and then $h\to 0$, both difference quotients converge to the derivative of $\co\bigl[\Phi(x,\,\cdot\,)\bigr]$ at $F(\theta)$, so that $\ir_F\bigl[J_x(x_n,\,\cdot\,)\bigr](\theta)$ converges to $\ir_F\bigl[J_x(x,\,\cdot\,)\bigr](\theta)$. Hence, the function $x\mapsto\ir_F\bigl[J_x(x,\,\cdot\,)\bigr](\theta)$ is continuous on $X$, and by definition of $\bar{J}$, the function $x\mapsto \bar{J}(x,\theta)$ is continuously differentiable, with $\bar{J}_{x}(x,\theta)=\ir_F\bigl[J_x(x,\,\cdot\,)\bigr](\theta)$ for every $x\in X$.

 Next, fix $x\in X$. We show that $\bar{J}_{x}(x,\theta)$ is negative if $\theta<\vartheta_{\star}(x)$, zero if $\vartheta_{\star}(x)\leq\theta\leq\vartheta^{\star}(x)$, and positive if $\theta>\vartheta^{\star}(x)$. Since $\co\bigl[\Phi(x,\,\cdot\,)\bigr]$ is convex and differentiable at $F(\theta)$, its derivative at $F(\theta)$ is negative if $F(\theta)$ lies to the left of its interval of minimizers, zero if $F(\theta)$ belongs to it, and positive if $F(\theta)$ lies to the right of it. Since this derivative is $\bar{J}_{x}(x,\theta)$ and $F$ is strictly increasing, the claim follows.

 Finally, let $x,y\in X$ be such that $\bar{J}_{x}(x,\theta)(y-x)\leq 0$. If $y>x$, then $\bar{J}_{x}(x,\theta)\leq 0$, so that $\theta\leq\vartheta^{\star}(x)$ by the previous step. Since $\vartheta^{\star}$ is nondecreasing by \cref{lem:sol_aux}(ii), we have $\theta\leq\vartheta^{\star}(z)$, and thus $\bar{J}_{x}(z,\theta)\leq 0$, for every $z\in[x,y]$. Therefore, $\bar{J}(y,\theta)\leq\bar{J}(x,\theta)$. Similarly, if $y<x$, then $\bar{J}_{x}(x,\theta)\geq 0$, so that $\theta\geq\vartheta_{\star}(x)$. Since $\vartheta_{\star}$ is nondecreasing, we have $\theta\geq\vartheta_{\star}(z)$, and thus $\bar{J}_{x}(z,\theta)\geq 0$, for every $z\in[y,x]$. Therefore, $\bar{J}(y,\theta)\leq\bar{J}(x,\theta)$.
\end{proof}

\subsection{Proof of \texorpdfstring{\cref{cor:continuity}}{Corollary 2}}\label{app:proof_continuity}

\begin{proof}
 Suppose that condition \eqref{cond:C} holds, and let $\xi$ be a solution to \eqref{eqn:problem} that is discontinuous at a continuity type $\theta_{0}\in(\ubar{\theta},\bar{\theta})$. Since $\xi$ is nondecreasing, its left and right limits at $\theta_{0}$ satisfy $\xi(\theta_{0}^{-})<\xi(\theta_{0}^{+})$. We show that $x\mapsto J(x,\theta_{0})$ is constant on $\bigl[\xi(\theta_{0}^{-}),\xi(\theta_{0}^{+})\bigr]$. The second claim of \cref{cor:continuity} follows, because a strictly quasi-concave function is not constant on any nondegenerate interval.

 Suppose, toward a contradiction, that $x\mapsto J(x,\theta_{0})$ is not constant on $\bigl[\xi(\theta_{0}^{-}),\xi(\theta_{0}^{+})\bigr]$. By \cref{prop:quasi_concavity}, $x\mapsto J(x,\theta_{0})$ is quasi-concave. Since it is also continuous, there exists $x_{0}$ in the interior of this interval such that
 \begin{equation*}
 J(x_{0},\theta_{0}) > \min\bigl\{J\bigl(\xi(\theta_{0}^{-}),\theta_{0}\bigr),J\bigl(\xi(\theta_{0}^{+}),\theta_{0}\bigr)\bigr\}.
 \end{equation*}
 Suppose that $J(x_{0},\theta_{0})>J\bigl(\xi(\theta_{0}^{-}),\theta_{0}\bigr)$. The other case is symmetric. For every $\theta\in\Theta$, we have $J(x_{0},\theta)-J\bigl(\xi(\theta),\theta\bigr)=\int_{\xi(\theta)}^{x_{0}}J_{x}(x,\theta)\,\diff x$. As $\theta\to\theta_{0}^{-}$, $\xi(\theta)$ converges to $\xi(\theta_{0}^{-})$ and, for every $x\in X$, $J_{x}(x,\theta)$ converges to $J_{x}(x,\theta_{0})$. Since $J_{x}$ is bounded, the bounded convergence theorem implies that $J(x_{0},\theta)-J\bigl(\xi(\theta),\theta\bigr)$ converges to $J(x_{0},\theta_{0})-J\bigl(\xi(\theta_{0}^{-}),\theta_{0}\bigr)>0$. Hence, there exists $\theta_{1}\in(\ubar{\theta},\theta_{0})$ such that $J(x_{0},\theta)>J\bigl(\xi(\theta),\theta\bigr)$ for every $\theta\in[\theta_{1},\theta_{0})$.

 Define $\chi\colon\Theta\to X$ by $\chi(\theta)\coloneqq\max\bigl\{\xi(\theta),x_{0}\bigr\}$ if $\theta\in[\theta_{1},\theta_{0}]$, and $\chi(\theta)\coloneqq\xi(\theta)$ otherwise. Since $\xi(\theta)\leq\xi(\theta_{0}^{-})<x_{0}$ for every $\theta<\theta_{0}$ and $\xi(\theta)\geq\xi(\theta_{0}^{+})>x_{0}$ for every $\theta>\theta_{0}$, the function $\chi$ is nondecreasing, and $\chi(\theta)=x_{0}$ for every $\theta\in[\theta_{1},\theta_{0})$. Since $F$ is continuous and strictly increasing,
 \begin{equation*}
 \int_{\Theta} \Bigl[J\bigl(\chi(\theta),\theta\bigr)-J\bigl(\xi(\theta),\theta\bigr)\Bigr] \, \diff F(\theta) = \int_{\theta_{1}}^{\theta_{0}} \Bigl[J(x_{0},\theta)-J\bigl(\xi(\theta),\theta\bigr)\Bigr] \, \diff F(\theta) > 0,
 \end{equation*}
 which contradicts the optimality of $\xi$.
\end{proof}

\subsection{Proof of \texorpdfstring{\cref{cor:uniqueness}}{Corollary 3}}\label{app:proof_uniqueness}

\begin{proof}
 Let $F\in\mathcal{F}$, so that condition \eqref{cond:C} holds by \cref{prop:sufficient}. Let $x,x'\in X$ be such that $x<x'$, and let $\alpha$ be as in the proof of \cref{prop:sufficient}, so that $J_{x}(x',\theta)<\alpha(\theta)J_{x}(x,\theta)$ for every $\theta\in\Theta$. Let $\theta\in\Theta^{\star}(x)$ and $\theta'\in\Theta^{\star}(x')$, and suppose that $\theta'<\theta$. Since $F$ is strictly increasing,
 \begin{align*}
 K(x',\theta)-K(x',\theta') & = -\int_{\theta'}^{\theta}J_{x}(x',t)\,\diff F(t) > -\int_{\theta'}^{\theta}\alpha(t)J_{x}(x,t)\,\diff F(t)
 \\
 & \geq \alpha(\theta')\bigl[K(x,\theta)-K(x,\theta')\bigr] \geq 0.
 \end{align*}
 The second inequality follows from Lemma~1 in \citet{QuahStrulovici2009}, applied after the change of variable $q=F(t)$, because $-\int_{t}^{\theta}J_{x}(x,s)\,\diff F(s)=K(x,\theta)-K(x,t)\geq 0$ for every $t\in[\theta',\theta]$. Hence, $K(x',\theta)>K(x',\theta')$, which contradicts $\theta'\in\Theta^{\star}(x')$. Therefore, $\vartheta^{\star}(x)\leq\vartheta_{\star}(x')$ for every $x,x'\in X$ such that $x<x'$. Since $\vartheta_{\star}$ is nondecreasing and $\vartheta_{\star}(x)\leq\vartheta^{\star}(x)$ for every $x\in X$, it follows that $\vartheta_{\star}(x)=\vartheta^{\star}(x)$ at every continuity point $x<\bar{x}$ of $\vartheta_{\star}$, and thus for all but countably many $x\in X$.

 Now let $\xi$ be a solution to \eqref{eqn:problem}. Then $\xi^{-1}$ solves \eqref{eqn:aux_problem} (see \cref{sec:inverse_formulation}), so that, by \cref{lem:sol_aux}(ii), $\xi^{-1}(x)\in\Theta^{\star}(x)$, and thus $\vartheta_{\star}(x)\leq\xi^{-1}(x)\leq\vartheta^{\star}(x)$, for almost every $x\in X$. Hence, $\xi^{-1}(x)=\vartheta^{\star}(x)$ for almost every $x\in X$. Let $\chi$ be another solution, so that $\chi^{-1}(x)=\vartheta^{\star}(x)$ for almost every $x\in X$ as well, and let $\theta\in\Theta$ be such that $\xi(\theta)<\chi(\theta)$. For every $x\in\bigl(\xi(\theta),\chi(\theta)\bigr)$, we have $\chi^{-1}(x)\leq\theta\leq\xi^{-1}(x)$, because $\chi(\theta)\geq x$ and $\xi(t)<x$ for every $t\leq\theta$. Hence, $\vartheta^{\star}(x)=\theta$ for almost every $x$ in this interval. Since $\vartheta^{\star}$ is nondecreasing, it takes each of its values on an interval, and at most countably many of these intervals are nondegenerate. Therefore, $\xi(\theta)<\chi(\theta)$ for at most countably many $\theta\in\Theta$. By symmetry, $\xi$ and $\chi$ coincide outside a countable set of types.
\end{proof}

\subsection{Proof of \texorpdfstring{\cref{prop:screening,prop:converse}}{Propositions 4 and 5}}\label{app:proof_screening}

\begin{proof}[Proof of \cref{prop:screening}]
 Let $K$ denote the aggregate marginal objective \eqref{eqn:AMO} of $J^{\Lambda}$.

 \emph{Case~(i).} Under condition \eqref{cond:CVQ}, condition \eqref{cond:C} holds by \cref{cor:ironing_concavity}.

 \emph{Case~(ii).} Let $\theta,\theta'\in\Theta$ be such that $\theta<\theta'$, and for every $x\in X$, let $D(x)\coloneqq\int_{\theta}^{\theta'}J^{\Lambda}_{x}(x,s)\,\diff F(s)$, so that $D(x)=K(x,\theta)-K(x,\theta')$. Since $J^{\Lambda}_{xx}$ is bounded, the function $D$ is differentiable by the bounded convergence theorem, and condition \eqref{cond:SC} states that $D'(x)<0$ whenever $D(x)\geq 0$. Let $x,x'\in X$ be such that $x<x'$. We show that $D(x')\leq 0$ if $D(x)\leq 0$, and that $D(x')<0$ if $D(x)<0$.

 Suppose first that $D(x)\leq 0$ and $D(x')>0$, and let $y$ be the largest $z\in[x,x']$ such that $D(z)\leq 0$, which exists because $D$ is continuous. Then $y<x'$ and $D(y)=0$, so that $D'(y)<0$. Hence, $D(z)<0$ for some $z\in(y,x']$, which contradicts the definition of $y$. Suppose now that $D(x)<0$ and $D(x')\geq 0$. By the previous step, $D(x')=0$, so that $D'(x')<0$. Hence, $D(z)>0$ for some $z\in(x,x')$, which contradicts the previous step, applied to $x$ and $z$.

 Therefore, $K(x,\theta')\geq K(x,\theta)$ implies $K(x',\theta')\geq K(x',\theta)$, and $K(x,\theta')>K(x,\theta)$ implies $K(x',\theta')>K(x',\theta)$. That is, $K(x',\,\cdot\,)$ dominates $K(x,\,\cdot\,)$ by the single crossing property of \citet{MilgromShannon1994}, and hence by the IDO.

 \emph{Case~(iii).} For every $(x,\theta)\in X\times\Theta$,
 \begin{equation*}
 \frac{J^{\Lambda}_{x}(x,\theta)}{v_{x}(x,\theta)} = \frac{\pi_{x}(x,\theta)}{v_{x}(x,\theta)}+\rho-\frac{\rho\bigl(\Lambda(\theta)-F(\theta)\bigr)}{f(\theta)}\frac{v_{x\theta}(x,\theta)}{v_{x}(x,\theta)}.
 \end{equation*}
 Since $(x,\theta)\mapsto v_{x}(x,\theta)$ is log-supermodular, for every $x,x'\in X$ such that $x<x'$, the function $\theta\mapsto\log v_{x}(x',\theta)-\log v_{x}(x,\theta)$ is nondecreasing, so that its derivative is nonnegative. Hence, $x\mapsto v_{x\theta}(x,\theta)/v_{x}(x,\theta)$ is nondecreasing for every $\theta\in\Theta$. Moreover, $x\mapsto \pi_{x}(x,\theta)/v_{x}(x,\theta)$ is nonincreasing for every $\theta\in\Theta$. Since $\Lambda(\theta)\geq F(\theta)$, it follows that $x\mapsto J^{\Lambda}_{x}(x,\theta)/v_{x}(x,\theta)$ is nonincreasing for every $\theta\in\Theta$. Therefore, condition \eqref{cond:C} holds by \cref{prop:sufficient}, applied with $a(x,\theta)=v_{x}(x,\theta)$.

 \emph{Case~(iv).} For every $(x,\theta)\in X\times\Theta$,
 \begin{equation*}
 \frac{J^{\Lambda}_{x}(x,\theta)}{v_{x\theta}(x,\theta)} = \frac{\sigma_{x}(x,\theta)}{v_{x\theta}(x,\theta)}-\frac{\rho\bigl(\Lambda(\theta)-F(\theta)\bigr)}{f(\theta)},
 \end{equation*}
 and the last term does not depend on $x$. Under condition \eqref{cond:CVU}, $x\mapsto\sigma_{x}(x,\theta)/v_{x\theta}(x,\theta)$ is nonincreasing for every $\theta\in\Theta$. Hence, $x\mapsto J^{\Lambda}_{x}(x,\theta)/v_{x\theta}(x,\theta)$ is nonincreasing for every $\theta\in\Theta$, and condition \eqref{cond:C} holds by \cref{prop:sufficient}, applied with $a(x,\theta)=v_{x\theta}(x,\theta)$.
\end{proof}

\begin{proof}[Proof of \cref{prop:converse}]
 If condition \eqref{cond:CVU} holds, then condition \eqref{cond:C} holds for every $F\in\mathcal{F}_{+}$ and every cumulative distribution function $\Lambda$ by case~(iv) of \cref{prop:screening}. Conversely, suppose that condition \eqref{cond:C} holds for every $F\in\mathcal{F}_{+}$ and every cumulative distribution function $\Lambda$. For every $(x,\theta)\in X\times\Theta$, $J^{\Lambda}_{x}(x,\theta)$ has the sign of the ratio $\sigma_{x}(x,\theta)/v_{x\theta}(x,\theta)$ minus $\rho\bigl(\Lambda(\theta)-F(\theta)\bigr)/f(\theta)$, and at every type in the interior of $\Theta$, the last term takes every nonzero real value as $F$ varies in $\mathcal{F}_{+}$ and $\Lambda$ puts all its mass on the lowest type or on the highest type. Hence, if the ratio fails to be nonincreasing in $x$ at such a type, then $x\mapsto J^{\Lambda}(x,\theta)$ is not quasi-concave for some such $F$ and $\Lambda$, and condition \eqref{cond:C} fails by \cref{prop:quasi_concavity}, which applies because every type in the interior of $\Theta$ is then a continuity type. The ratio is thus nonincreasing in $x$ at every type in the interior of $\Theta$, and at the endpoints of $\Theta$ as well, because it is continuous in $\theta$.

 It remains to show that $v_{x\theta}$ is log-supermodular. Suppose that it is not. Then there exist $x,x'\in X$ such that $x<x'$ and $\theta\mapsto v_{x\theta}(x',\theta)/v_{x\theta}(x,\theta)$ is not nondecreasing. This ratio is the derivative of $v_{x}(x',\theta)$ with respect to $v_{x}(x,\theta)$ as $\theta$ varies, so that $v_{x}(x',\theta)$ is not a convex function of $v_{x}(x,\theta)$. Hence, there exist $\theta_{1},\theta_{2},\theta_{3}$ in the interior of $\Theta$ such that $\theta_{1}<\theta_{2}<\theta_{3}$ and $A(x')/A(x)>B(x')/B(x)$, where, for every $y\in X$, $A(y)\coloneqq v_{x}(y,\theta_{2})-v_{x}(y,\theta_{1})$ and $B(y)\coloneqq v_{x}(y,\theta_{3})-v_{x}(y,\theta_{2})$ are positive. Therefore, there exists $p\in(0,1)$ such that $pA(x)<{(1-p)}B(x)$ and $pA(x')>{(1-p)}B(x')$. Let $\Lambda$ put all its mass on $\theta_{2}$, let $\varepsilon>0$ be such that $p+\varepsilon(\theta_{3}-\theta_{1})<1$, and let $F\in\mathcal{F}_{+}$ be such that $F(\theta_{1})=p$ and $f(s)=\varepsilon$ for every $s\in[\theta_{1},\theta_{3}]$. For every $y\in X$ and $t\in[\theta_{1},\theta_{3}]$,
 \begin{equation*}
 K(y,t)-K(y,\theta_{3})=\int_{t}^{\theta_{3}}\Bigl[\varepsilon\sigma_{x}(y,s)-\rho\bigl(\Lambda(s)-F(s)\bigr)v_{x\theta}(y,s)\Bigr]\,\diff s,
 \end{equation*}
 where $\Lambda(s)-F(s)$ lies between $-p-\varepsilon(\theta_{3}-\theta_{1})$ and $-p$ if $s<\theta_{2}$, and between $1-p-\varepsilon(\theta_{3}-\theta_{1})$ and $1-p$ otherwise. Hence, when $\varepsilon$ is small enough, the integrand is positive on $[\theta_{1},\theta_{2})$ and negative on $[\theta_{2},\theta_{3}]$, so that $K(y,t)-K(y,\theta_{3})\leq\max\bigl\{K(y,\theta_{1})-K(y,\theta_{3}),0\bigr\}$. Moreover, as $\varepsilon\to 0$, $K(y,\theta_{1})-K(y,\theta_{3})$ converges to $\rho\bigl[pA(y)-(1-p)B(y)\bigr]$. Therefore, when $\varepsilon$ is small enough, $K(x,\theta_{3})\geq K(x,t)$ for every $t\in[\theta_{1},\theta_{3}]$, but $K(x',\theta_{3})<K(x',\theta_{1})$, which contradicts condition \eqref{cond:C}.
\end{proof}

\end{appendices}

\bibliographystyle{ecta}
\bibliography{references}

\end{document}